\pdfoutput=1
\documentclass{amsart}

\usepackage{amscd}
\usepackage{bbm}
\usepackage{mathrsfs}
\usepackage{eucal}
\usepackage{faktor}
\usepackage{xfrac}
\usepackage{braket}
\usepackage{relsize} 
\usepackage{nccmath}
\usepackage{mathtools}
\usepackage{comment}
\usepackage{verbatim}
\usepackage{wasysym}
\usepackage{graphicx}
\usepackage{caption}
\usepackage{import}
\usepackage{latexsym}
\usepackage{amsfonts}
\usepackage{amssymb}
\usepackage{amsmath}
\usepackage{mathtext}
\usepackage{cite}
\usepackage{enumerate}
\usepackage{float}
\usepackage{amsthm}
\usepackage{upgreek}
\usepackage{nicefrac}
\usepackage{multicol}
\usepackage{rotating}
\usepackage{array}
\usepackage{microtype}
\usepackage{vwcol, blkarray} 

\usepackage{etoolbox}
\makeatletter
\pretocmd{\chapter}{\addtocontents{toc}{\protect\addvspace{15\p@}}}{}{}
\pretocmd{\section}{\addtocontents{toc}{\protect\addvspace{5\p@}}}{}{}
\makeatother
\let\oldtocsection=\tocsection
\let\oldtocsubsection=\tocsubsection
\let\oldtocsubsubsection=\tocsubsubsection
\renewcommand{\tocsection}[2]{\hspace{0em}\oldtocsection{#1}{#2}}
\renewcommand{\tocsubsection}[2]{\hspace{1.8em}\oldtocsubsection{#1}{#2}}
\renewcommand{\tocsubsubsection}[2]{\hspace{4.4em}\oldtocsubsubsection{#1}{#2}}

\usepackage[svgnames]{xcolor}
\definecolor{linkcolor}{HTML}{e88d67} 
\definecolor{citecolor}{HTML}{e88d67} 
\definecolor{urlcolor}{HTML}{e88d67} 
\definecolor{myNewColorA}{HTML}{fec3a6}
\definecolor{myNewColorB}{HTML}{ffaf80}
\definecolor{myNewColorC}{HTML}{fb8f67}
\definecolor{seagreen}{HTML}{337180}
\definecolor{mseagreen}{HTML}{369673}
\definecolor{darksalmon}{HTML}{e88d67}
\definecolor{silver}{HTML}{bbbbbb}
\definecolor{flowerblue}{HTML}{4e77fc}
\definecolor{tomato}{HTML}{ff6347}
\definecolor{orange}{HTML}{f2b13d}
\definecolor{darkgray}{HTML}{939393}

\usepackage[
  bookmarks = true,
  bookmarksopen = true,
  colorlinks = , 
  urlcolor = urlcolor, 
  linkcolor = linkcolor, 
  citecolor = citecolor, 
  linktoc = all,
  pagebackref = true
]{hyperref} 
\mathtoolsset{showonlyrefs,showmanualtags}

\DeclareMathOperator{\spn}{Span}

\newcommand{\br}[1]{\left( #1 \right)}
\newcommand{\pbr}[1]{\left\{ #1 \right\}}

\newcommand{\abr}[1]{\langle #1 \rangle}
\newcommand{\abs}[1]{\left| #1 \right|}

\newcommand{\tomato}[1]{{\color{tomato} #1}}

\theoremstyle{plain}
\newtheorem{thm}{Theorem}[]

\newtheorem{prop}{Proposition}[]

\newtheorem{corl}{Corollary}[]

\theoremstyle{definition}
\newtheorem{defn}{Definition}[]

\newtheorem{exmp}{Example}[]

\theoremstyle{remark}
\newtheorem{rem}{Remark}

\theoremstyle{remark}

\theoremstyle{remark}

\usepackage{chngcntr}
\counterwithin*{thm}{section} 
\counterwithin*{lem}{section} 
\counterwithin*{claim}{section} 
\counterwithin*{prop}{section} 
\counterwithin*{corl}{section} 
\counterwithin*{defn}{section} 
\counterwithin*{exmp}{section} 
\counterwithin*{ex}{section} 
\counterwithin*{rem}{section} 

\usepackage{apptools}
\AtAppendix{\counterwithin{thm}{section}}
\AtAppendix{\counterwithin{lem}{section}}
\AtAppendix{\counterwithin{claim}{section}}
\AtAppendix{\counterwithin{prop}{section}}
\AtAppendix{\counterwithin{corl}{section}}
\AtAppendix{\counterwithin{defn}{section}}
\AtAppendix{\counterwithin{exmp}{section}}
\AtAppendix{\counterwithin{ex}{section}}
\AtAppendix{\counterwithin{rem}{section}}

\allowdisplaybreaks

\usepackage{tikz}

\begin{document}

    \title[A non-commutative sixth $q$-Painlevé hierarchy]{A non-commutative sixth $q$-Painlevé hierarchy}

    \author{Irina Bobrova}
    \noindent\address{\noindent 
    Technische Universität Berlin, Institut für Mathematik, MA 7-1, Str. des 17. Juni 136, 10623 Berlin, Germany
    }
    \email{irrrina.bobrova@gmail.com}
    
    \subjclass{Primary 39A13. Secondary 20F55, 16K40, 81R50.} 
    \keywords{non-commutative discrete systems, Painlevé equations, Bäcklund transformations, affine Weyl~groups, quantum tori, log-canonical Poisson brackets}
    
    \begin{abstract}
    We construct a non-commutative extended birational representation of the affine Weyl group $W$ of type $D_{N+2}^{(1)}$ and investigate its extension $\widetilde W$.
    For $N=2m+1$, we derive a non-commutative analog of the so-called $q$-Painlevé VI hierarchy introduced in \cite{masuda2015q}. We establish sufficient conditions under which the hierarchy admits certain conserved quantities. 
    These conditions lead to cyclic commutation relations between the dynamical variables, providing a realization of the hierarchy on quantum tori. We investigate the associated semiclassical Poisson structure and show that the commutative counterparts of the constructed hierarchy are birational symplectic maps.
    We also present explicitly the first two members of the hierarchy associated with types $D_5^{(1)}$ and $D_7^{(1)}$, respectively.
    \end{abstract}
    
    \maketitle
    
    \tableofcontents
    
    \section{Introduction}

The Painlevé equations and their discrete analogues constitute an important class of integrable systems that appear in various areas of mathematics and mathematical physics. One of their remarkable properties is the existence of Bäcklund transformations that form an affine Weyl group structure. In the discrete setting, extended birational representations of these groups provide a natural way of constructing discrete systems \cite{noumi1998affine}. Namely, the dynamics of a discrete Painlevé system can be associated with the action of a translation element of the corresponding extended affine Weyl group.

The construction of higher-order analogues of the Painlevé equations is motivated, in particular, by the problem of extending their algebraic and geometric properties to higher-dimensional phase spaces. Several hierarchies of differential and discrete Painlevé systems have been introduced from this point of view  \cite{noumi1998higher}, \cite{sasano2006higher}. Among them, we are interested in the hierarchy of $q$-Painlevé systems associated with the extended affine Weyl group of type $D_{2m+3}^{(1)}$, whose first member is the sixth $q$-Painlevé equation \cite{jimbo1996q}.
The corresponding commutative hierarchy was studied by T. Masuda \cite{masuda2015q}, \cite{masuda2020}, who used the extended birational representation introduced in the paper \cite{tsuda2009tropical}. Note that this hierarchy can be considered as a multiplicative analog of the so-called Sasano systems \cite{sasano2006higher}.

\medskip
Another direction in the theory of Painlevé equations is related to the construction of their non-commutative analogues. Apart from extending the class of integrable systems, such generalizations allow one to investigate which properties of the original commutative systems are independent of the commutativity of the dynamical variables. In particular, it is natural to ask whether the birational representations of affine Weyl groups underlying the discrete Painlevé equations admit non-commutative generalizations and whether the corresponding translation elements give rise to non-commutative discrete systems.

Various approaches to the construction of non-commutative and quantum analogues of the Painlevé equations have been developed. Among them are approaches based on the compatibility conditions of linear systems \cite{bobrova2026non}, reductions of integrable systems \cite{doliwa2013non}, \cite{adler2020},  \cite{xenitidis2025noncommutative}, Schlesinger systems \cite{Kawakami_2015}, \cite{kawakami2020q}, \cite{kawakami2023q}, and birational representations of affine Weyl groups \cite{nagoya2004quantum}, \cite{nagoya2008quantum}. In~particular, quantum analogues of the Bäcklund transformations and discrete Painlevé equations were studied in \cite{hasegawa2011quantizing}, \cite{kuroki2011quantum}, \cite{moriyama2021quantum}. Non-commutative and matrix analogues of the sixth $q$-Painlevé equation were obtained in \cite{doliwa2013non}, \cite{kawakami2020q}, \cite{bobrova2025non}.

Although the quantum and non-commutative approaches are closely related, we distinguish between them in the present paper. Namely, in the non-commutative setting, the dynamical variables are regarded as elements of a division ring $\mathcal{R}$, whereas in the quantum setting one usually imposes particular commutation relations between these elements. Thus, it is of interest to investigate to what extent such commutation relations are compatible with the extended birational representations and the corresponding discrete dynamics.

\medskip
The aim of the present paper is to construct a non-commutative hierarchy of the sixth $q$-Painlevé equation by means of a non-commutative extended birational representation of the extended affine Weyl group~\cite{bobrova2024affine}.

We first construct a non-commutative extended birational representation of the affine Weyl group $W$ of type $D_{N+2}^{(1)}$ for arbitrary $N\geq 3$ (see Theorem \ref{thm:s}). The representation is defined on a set of non-commutative dynamical variables $f_j$, $j = 0, \dots, N$ and a set of central root variables $a_i$, $i = 0, \dots, N + 2$. The extended birational representation preserves the group structure and admits the following invariant quantities
\begin{gather}
    \begin{aligned}
    I 
    &= f_0 \, f_1 \, \dots \, f_N
    &&&&
    (N\ \text{even}),
    \end{aligned}
    \\[2mm]
    \begin{aligned}
    I_1 
    &= f_0 \, f_2 \, \dots \, f_{N - 1},
    &&&
    I_2 
    &= f_1 \, f_3 \, \dots \, f_N
    &&&&
    (N\ \text{odd}).
    \end{aligned}
\end{gather}
Furthermore, for odd $N$, we extend this representation to the extended affine Weyl group $\widetilde W$ by introducing non-commutative analogues of the transformations associated with the automorphisms of the corresponding Dynkin diagram. {We show that the centrality of the multiplicative
commutators
\begin{align}
    &&
    I_{ij}
    &:=
    f_i f_j f_i^{-1} f_j^{-1}
    &
    (i,j = 0, \dots, N)
    &&
\end{align}
is sufficient for the verification of the fundamental
relations.
However, this assumption does not, in general,
ensure the compatibility of the defining commutation
relations with the $\widetilde W$-action.}

To obtain a well-defined extended birational representation, we investigate the action of the generators of~$\widetilde W$ on the multiplicative commutators $I_{ij}$. In the theory of non-commutative integrable systems, additive commutators often appear as first integrals of differential systems or difference systems of $d$-type, while their multiplicative counterparts appear as conserved quantities of discrete systems of multiplicative type (see, e.g. \cite{difrancesco2010discrete}, \cite{bershtein2023hamiltonian}, \cite{bobrova2025non}). In general, the elements $I_{ij}$ are neither invariant under the action of the affine Weyl group $W$ nor of its extension $\widetilde W$. Under the centrality assumption on these elements, we establish sufficient conditions for their invariance under the action of the simple reflections. Together with the action of the diagram automorphisms, these conditions allow us to construct an extended birational representation of $\widetilde W$ on the skew field of fractions of a quantum torus with two central parameters $\kappa$ and $\lambda$ (see Theorem~\ref{thm:pi}).

\medskip
Having constructed an extended birational representation for odd $N=2m+1$, we derive a family of non-commutative discrete systems by taking the translation element $T\in\widetilde W$ used in the commutative setting. The multiplicative commutators $I_{ij}$ are preserved under the corresponding discrete time evolution.

Taking into account the invariant quantities of the $W$-action, we impose two normalization conditions $I_1=I_2=1$ that are compatible with the $\widetilde W$-action and allow us to reduce the number of dynamical variables from $2m+2$ to $2m$. Moreover, these conditions reduce the two central parameters $\kappa$ and $\lambda$ to a single parameter $\kappa$ and lead to the cyclic commutation relations
\begin{align}
    &&
    f_j f_{j+1}
    &= \kappa \, f_{j+1}f_j,
    &
    f_i f_j
    &= f_j f_i
    &
    (j\not\equiv i\pm1
    \,\,(\text{\rm mod } 2m+2)),
    &&
\end{align}
where the indices are taken modulo $2m+2$.

As a result, we obtain a family of discrete systems realized on quantum tori with $2m$ generators. The discrete time evolution preserves the cyclic commutation relations and, in particular, the element $\kappa$, which can be regarded as an additional parameter of the systems. The main result concerning the construction of the corresponding hierarchy is formulated in Theorem~\ref{thm:qPVI_hierarchy} in Section \ref{sec:qPVIm}, followed by an explicit presentation of its first two members, associated with the extended affine Weyl groups of types $D_5^{(1)}$ and $D_7^{(1)}$, respectively.

Furthermore, by considering the semiclassical limit of the cyclic commutation relations, we obtain log-canonical Poisson brackets compatible with the $T$-action. The normalization conditions $I_1=I_2=1$ admit a geometric interpretation as the restriction to a symplectic leaf of the corresponding Poisson torus. Thus, the constructed non-commutative hierarchy can also be regarded as a quantization of its commutative counterpart with respect to the resulting symplectic structure.

\medskip
Let us briefly discuss the relation between the obtained results and the existing ones. In the commutative setting, the extended birational representations and the corresponding hierarchy of $q$-Painlevé systems of type~$D_{2m+3}^{(1)}$ were studied by T.~Masuda~\cite{masuda2015q} and can be considered as a multiplicative analog of the Sasano systems \cite{sasano2006higher}. In particular, the four-dimensional system of type~$D_7^{(1)}$ was investigated in~\cite{masuda2020}. The present construction is motivated by these commutative examples and extends them to the~non-commutative~case.

The problem of quantization of birational representations of affine Weyl groups was considered in a more general framework by G.~Kuroki \cite{kuroki2011quantum}. Quantum birational representations associated with discrete Painlevé equations were also studied in \cite{nagoya2004quantum}, \cite{hasegawa2011quantizing}. In contrast to these approaches, we start with non-commutative birational transformations without prescribing particular commutation relations between the dynamical variables $f_j$. Such relations arise naturally when investigating the compatibility of the extended birational representation with the centrality and invariance of the multiplicative commutators $I_{ij}$. The resulting quantum torus realization then allows us to establish a connection between the non-commutative hierarchy and the Poisson geometry of its commutative counterpart.

For the first member of the hierarchy, $q$-PVI, several non-commutative, quantum, and matrix analogues are already known \cite{doliwa2013non}, \cite{hasegawa2011quantizing}, \cite{kawakami2020q}, \cite{bobrova2025non}. In particular, the construction considered in the present paper extends the result obtained in \cite{bobrova2025non} for the sixth $q$-Painlevé equation to the higher-order members. To the best of our knowledge, a non-commutative hierarchy associated with the extended affine Weyl group of type $D_{2m+3}^{(1)}$ and preserving the above multiplicative commutators has not yet been derived. Thus, the novelty of the present paper lies not only in the construction of higher-order non-commutative discrete systems but also in the investigation of their conserved quantities and the resulting quantum and Poisson structures.

\medskip
The paper is organized as follows. In Section~\ref{sec:prel}, we recall the necessary facts concerning affine Weyl groups and discrete systems. Section~\ref{sec:birrepDN2} is devoted to the construction of a non-commutative extended birational representation of the affine Weyl group $W$ of type $D_{N+2}^{(1)}$ and its extension $\widetilde W$. We investigate the invariant quantities of these representations and establish sufficient conditions for their realization on quantum tori. In Section~\ref{sec:qPVIm}, we derive the non-commutative hierarchy of the sixth $q$-Painlev\'e equation by means of a translation element~$T\in\widetilde W$. We discuss the reduction of the corresponding quantum torus and explicitly present the first two members of the hierarchy. In Section~\ref{sec:quantum_Poisson}, we investigate the Poisson structure arising from the cyclic commutation relations and show that the commutative counterparts of the constructed systems are birational symplectic maps. We conclude the paper with a discussion of future research directions and open problems.


\section{Preliminaries}
\label{sec:prel}

In this section, we briefly recall the notion of a non-commutative discrete system and discuss the method of constructing such systems by using extended birational representations of affine Weyl groups. This approach was initially developed in the commutative setting in \cite{noumi1998affine} and later generalised to the non-commutative case in \cite{bobrova2024affine}. We refer the reader to these papers for further details.

\subsection{Non-commutative O$\Delta$Es}
\label{sec:ncODE}

Let $\mathcal{R}$ be an associative unital division ring over $\mathbb{C}$ and let $\mathcal{Z}(\mathcal{R})$ denote its center. We consider two sets of elements
\begin{align}
    &&
    {\rm f}
    &= \pbr{f_1,\dots,f_k},
    &
    {\rm \alpha}
    &= \pbr{\alpha_1,\dots,\alpha_l},
    &&
\end{align}
where $f_i \in \mathcal{R}$ and $\alpha_j \in \mathcal{Z}(\mathcal{R})$. We will refer to the elements $f_i$ and $\alpha_j$ as \textit{functions} and \textit{parameters},
respectively.

Suppose that the functions and parameters depend
on the discrete variable $n\in\mathbb{Z}$.
We denote them by $f_{i,n}$ and $\alpha_{j,n}$,
respectively. We also write ${\rm f_n} = \pbr{f_{1,n}, \dots, f_{k, n}}$ and ${\rm \alpha_n} = \pbr{\alpha_{1, n}, \dots, \alpha_{l, n}}$.

\begin{defn}
\label{def:shift}
On the lattice $\mathbb{Z}$, a \textit{shift operator}~$T$ is a $\mathbb C$-linear automorphism of $\mathcal{R}$ such that 
\begin{align}
    &&
    T(f_{i,n})
    &= f_{i,n+1},
    &
    T(\alpha_{j,n})
    &= \alpha_{j,n+1},
    &&
\end{align}
and {$T\br{a \, b} = T(a) \, T(b)$ for every $a, b \in \mathcal{R}$.}
\end{defn}
If $T\br{c} = c$ for some $c \in \mathcal{R}$, we call $c$ a \textit{constant}. We also use the notation
\begin{align}
    &&
    \bar c
    &:= T(c),
    &
    \underline c
    &:= T^{-1}(c)
    .
    &&
\end{align}

\begin{defn}
\label{def:ncdiscrsys}
A \textit{system of non-commutative ordinary
difference equations} {\rm (O$\Delta$Es)}
is the set of relations~in~$\mathcal{R}$
\begin{align}
    \label{eq:ncdsys}
    &&
    T(f_{i,n})
    &= F_i({\rm f}_n; {\rm \alpha}_n),
    &
    T(\alpha_{j,n})
    &= G_j({\rm \alpha}_n),
    &&
\end{align}
where $i=1,\dots,k$, $j=1,\dots,l$, and $F_i({\rm f}_n; {\rm \alpha}_n) \in \mathcal{R}$, $G_j({\rm \alpha}_n) \in \mathcal{Z}(\mathcal{R})$.
\end{defn}

Depending on the action of the shift operator on the parameters, one distinguishes between \textit{autonomous} and \textit{non-autonomous discrete systems}. In particular, the discrete Painlevé equations belong to the class of non-autonomous discrete systems.
In the additive and multiplicative cases, the evolution of the parameters is typically given by
\begin{align}
    &&
    T(\alpha_j)
    &= \alpha_j + k_j\delta,
    &
    T(a_j)
    &= q^{k_j}a_j,
    &&
\end{align}
respectively, where $k_j\in\mathbb{Z}$ and
$\delta,q\in\mathcal{Z}(\mathcal{R})$ are
invariant under the $T$-action.

\begin{defn}
An element
$I=I({\rm f}_n;{\rm \alpha}_n)\in\mathcal{R}$
is a \textit{conserved quantity}
{\rm (}or a \textit{first integral}{\rm )}
of the system \eqref{eq:ncdsys} if
\begin{align}
    T(I)=I.
\end{align}
\end{defn}

\begin{exmp}
Consider the autonomous non-commutative discrete system \cite{difrancesco2010discrete}
\begin{align}
    &&
    \bar f
    &= f g f^{-1},
    &
    \bar g
    &= \br{1 + a g} f^{-1},
    &&
\end{align}
where $f,g\in\mathcal{R}$ and
$a\in\mathcal{Z}(\mathcal{R})$ is a constant.
The multiplicative commutator $I = f g f^{-1} g^{-1}$ is its first integral.
\end{exmp}

\subsection{Affine Weyl groups and discrete systems}
\label{sec:W2sys}

One of the approaches to the construction of discrete Painlevé equations is based on extended birational representations of affine Weyl groups. Namely, the action of a translation element of an affine Weyl group on a set of functions and parameters gives rise to a discrete dynamical system. We briefly recall this construction.

\medskip
Let $C(R)=(c_{ij})$ be a generalised Cartan matrix associated with an affine root system $R$ and indexed by $i,j\in I:=\pbr{0,\dots,n}$. We consider the sets of simple roots $\Delta = \pbr{\alpha_0,\dots,\alpha_n}$ and simple co-roots $\Delta^\vee = \pbr{\alpha_0^\vee,\dots,\alpha_n^\vee}$ and the corresponding root and co-root lattices
\begin{align}
    &&
    Q
    &:= \spn_\mathbb{Z}\Delta,
    &
    Q^\vee
    &:= \spn_\mathbb{Z}\Delta^\vee
    &&
\end{align}
with the natural pairing $\abr{\,\cdot\,,\,\cdot\,}: Q\times Q^\vee\to\mathbb{Z}$ given by $\abr{\alpha_i,\alpha_j^\vee}=c_{ij}$.

Let $\Gamma(R)$ be the Dynkin diagram associated with the root system $R$. We write $i\sim j$ if the vertices $i$ and $j$ of $\Gamma (R)$ are connected by an edge. The affine Weyl group $W=W(R)$ is generated by the simple reflections~$s_i$,~$i\in I$, whose fundamental relations are encoded by the Dynkin diagram $\Gamma(R)$. In the simply-laced case, these relations read as
\begin{gather}
    \label{eq:W_rel}
    \begin{gathered}
    \begin{aligned}
    s_i^2 &= 1,
    &&&&&
    (s_i s_j)^{m_{ij}} &= 1
    &&&&&
    (i,j = 0, \, \dots, n),
    \end{aligned}
    \\[2mm]
    \begin{aligned}
    m_{ij} &=
    \pbr{
    1, \, i = j;  \,
    3, \, i \sim j; \,
    2, \, i\not\sim j \, \wedge \,  i\neq j  
    }.
    \end{aligned}
    \end{gathered}
\end{gather}
The action of the simple reflections on the root lattice $Q$ is defined by
\begin{align}
    \label{eq:refl}
    s_i(\alpha_j)
    = \alpha_j
    - \abr{\alpha_j,\alpha_i^\vee}\alpha_i
    = \alpha_j-c_{ij}\alpha_i,
\end{align}
while, for the multiplicative roots $a_i=\exp(\alpha_i)$, this action reads as
\begin{align}
    \label{eq:refl_mult}
    s_i(a_j)
    = a_j a_i^{-c_{ij}}.
\end{align}
These actions extend to automorphisms of the fields $\mathbb{C}({\alpha})$ and $\mathbb{C}({a})$, respectively.

\medskip
To construct a non-commutative extended birational representation of the affine Weyl group $W (R)$, we consider the skew field
\begin{align}
    \mathcal{K}({\rm \alpha},{\rm f})
    &:=
    \mathbb{C}({\rm \alpha})
    \abr{f_1,\dots,f_k}
    ,
\end{align}
generated by the elements $f_i$ over the central field $\mathbb{C}({\alpha})$. In the multiplicative case, we similarly consider~$\mathcal{K}({a},{\rm f})$.

We extend the action of the simple reflections from the parameters to the functions by defining
\begin{align}
    &&
    s_i(f_j)
    &= F_{ij}({\rm f};{\alpha}),
    &
    F_{ij}({\rm f};{\alpha})
    &\in \mathcal{K}({\rm \alpha},{\rm f})
    &&
\end{align}
in such a way that they satisfy the fundamental relations \eqref{eq:W_rel}. Then, these transformations, together with the action on the parameters, define a non-commutative extended birational representation of $W(R)$.
In particular, if certain algebraic relations between the functions are imposed, these relations must be preserved under the corresponding transformations.

The representation can be further extended by introducing transformations associated with automorphisms of the Dynkin diagram.
Denoting the corresponding group of automorphisms by $\Omega(R)$, we consider the extended affine Weyl group $\widetilde W (R) = W(R) \rtimes \Omega (R)$.
To obtain an extended birational representation~of~$\widetilde W(R)$, one has to define the action of the elements of $\Omega(R)$ on the functions and parameters and verify the corresponding fundamental relations.

\medskip
Turning to the construction of discrete systems, recall that the affine Weyl group admits the decomposition $W = W_0 \ltimes M$, where $W_0$ is the underlying finite Weyl group and $M$ is the translation lattice, which in the simply-laced untwisted case coincides with the finite root lattice $Q_0$.
The $W$-invariant elements
\begin{align}
    &&
    \delta
    &= \sum_{i\in I} d_i\alpha_i,
    &
    q
    &= \prod_{i\in I} a_i^{d_i},
    &&
\end{align}
where $d_i$ are the Kac labels, play the roles of the additive and multiplicative step parameters, respectively. The action of a translation element $t_\mu\in M$ on the root variables takes the form
\begin{align}
    &&
    t_\mu(\alpha_i)
    &= \alpha_i+k_i\delta,
    &
    t_\mu(a_i)
    &= q^{k_i}a_i,
    &&
\end{align}
where $k_i\in\mathbb{Z}$ are determined by the element $\mu\in M$.

Suppose that a non-commutative extended birational representation of $W(R)$ is given. Then the action of the translation element $T:=t_\mu$ on the functions and parameters defines a non-commutative discrete system of the form
\begin{align}
    \label{eq:dys}
    &&
    T(f_j)
    &= F_{j}({\rm f}; {\rm \alpha}),
    &
    T(\alpha_i)
    &= \alpha_i+k_i\delta,
    &&
\end{align}
in the additive case, and
\begin{align}
    \label{eq:dys_mult}
    &&
    T(f_j)
    &= F_{j}({\rm f}; a),
    &
    T(a_i)
    &= q^{k_i}a_i,
    &&
\end{align}
in the multiplicative case. The elements $f_j$ play the roles of the \textit{dynamical variables}, while the root variables are regarded as \textit{parameters} of the system.

\medskip
The same construction can be carried out within the extended affine Weyl group $\widetilde W(R)$ by considering its translation elements. Since discrete Painlevé equations are closely related to these groups, we are interested in constructing their non-commutative extended birational representations. Below, we apply this approach to the case $R=D_{N+2}^{(1)}$. 

\section{A birational representation of \texorpdfstring{$W(D_{N+2}^{(1)})$}{WDN2} and its extension}
\label{sec:birrepDN2}

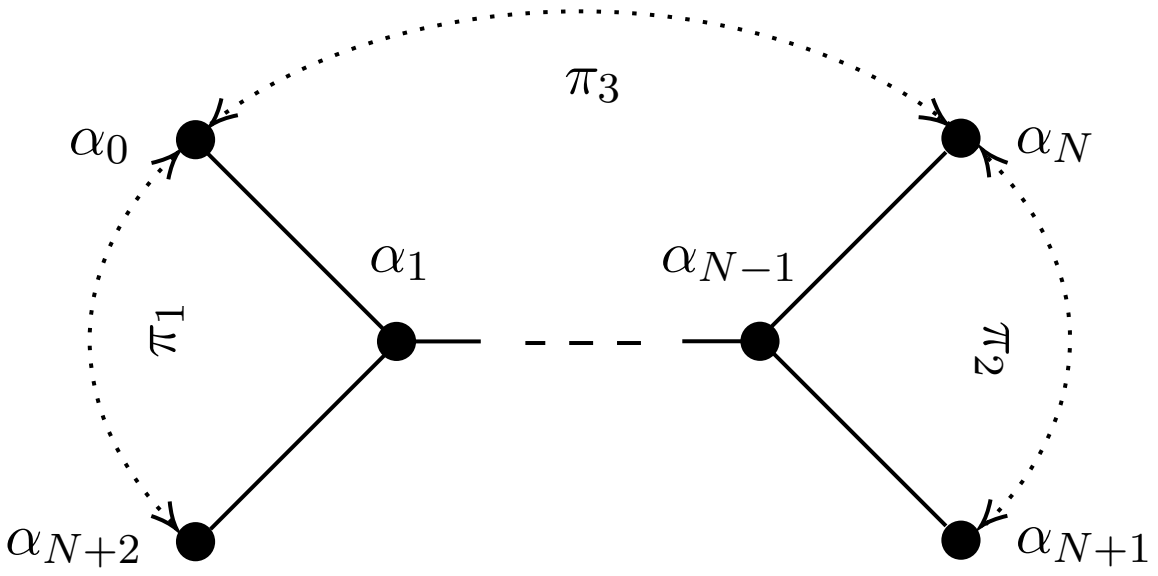
\begin{figure}[H]
    \centering
    \tikzset{every picture/.style={line width=0.75pt}} 

\begin{tikzpicture}[x=0.75pt,y=0.75pt,yscale=-1,xscale=1]

\draw    (72.36,155.62) -- (72.6,155.91) ;
\draw [shift={(73.84,157.48)}, rotate = 231.7] [color={rgb, 255:red, 0; green, 0; blue, 0 }  ][line width=0.75]    (6.56,-2.94) .. controls (4.17,-1.38) and (1.99,-0.4) .. (0,0) .. controls (1.99,0.4) and (4.17,1.38) .. (6.56,2.94)   ;
\draw    (73.25,63.89) ;
\draw [shift={(74.19,62.91)}, rotate = 134.08] [color={rgb, 255:red, 0; green, 0; blue, 0 }  ][line width=0.75]    (6.56,-2.94) .. controls (4.17,-1.38) and (1.99,-0.4) .. (0,0) .. controls (1.99,0.4) and (4.17,1.38) .. (6.56,2.94)   ;

\draw  [fill={rgb, 255:red, 0; green, 0; blue, 0 }  ,fill opacity=1 ] (74.15,160.6) .. controls (74.15,158.17) and (76.13,156.19) .. (78.56,156.19) .. controls (81,156.19) and (82.98,158.17) .. (82.98,160.6) .. controls (82.98,163.04) and (81,165.02) .. (78.56,165.02) .. controls (76.13,165.02) and (74.15,163.04) .. (74.15,160.6) -- cycle ;
\draw  [fill={rgb, 255:red, 0; green, 0; blue, 0 }  ,fill opacity=1 ] (74.15,59.73) .. controls (74.15,57.29) and (76.13,55.32) .. (78.56,55.32) .. controls (81,55.32) and (82.98,57.29) .. (82.98,59.73) .. controls (82.98,62.17) and (81,64.14) .. (78.56,64.14) .. controls (76.13,64.14) and (74.15,62.17) .. (74.15,59.73) -- cycle ;
\draw    (129.44,110.35) -- (82.33,157.46) ;
\draw    (81.67,63.24) -- (128.78,110.35) ;
\draw  [fill={rgb, 255:red, 0; green, 0; blue, 0 }  ,fill opacity=1 ] (124.59,110.35) .. controls (124.59,107.91) and (126.56,105.94) .. (129,105.94) .. controls (131.44,105.94) and (133.41,107.91) .. (133.41,110.35) .. controls (133.41,112.79) and (131.44,114.76) .. (129,114.76) .. controls (126.56,114.76) and (124.59,112.79) .. (124.59,110.35) -- cycle ;
\draw    (264.79,54.05) -- (265.41,54.52) ;
\draw [shift={(267,55.74)}, rotate = 217.51] [color={rgb, 255:red, 0; green, 0; blue, 0 }  ][line width=0.75]    (6.56,-2.94) .. controls (4.17,-1.38) and (1.99,-0.4) .. (0,0) .. controls (1.99,0.4) and (4.17,1.38) .. (6.56,2.94)   ;
\draw  [fill={rgb, 255:red, 0; green, 0; blue, 0 }  ,fill opacity=1 ] (266.22,59.35) .. controls (266.22,56.91) and (268.2,54.94) .. (270.64,54.94) .. controls (273.07,54.94) and (275.05,56.91) .. (275.05,59.35) .. controls (275.05,61.79) and (273.07,63.76) .. (270.64,63.76) .. controls (268.2,63.76) and (266.22,61.79) .. (266.22,59.35) -- cycle ;
\draw  [fill={rgb, 255:red, 0; green, 0; blue, 0 }  ,fill opacity=1 ] (266.22,160.22) .. controls (266.22,157.79) and (268.2,155.81) .. (270.64,155.81) .. controls (273.07,155.81) and (275.05,157.79) .. (275.05,160.22) .. controls (275.05,162.66) and (273.07,164.64) .. (270.64,164.64) .. controls (268.2,164.64) and (266.22,162.66) .. (266.22,160.22) -- cycle ;
\draw    (266.87,62.86) -- (220.2,109.53) ;
\draw    (220.2,109.97) -- (266.87,156.64) ;
\draw  [fill={rgb, 255:red, 0; green, 0; blue, 0 }  ,fill opacity=1 ] (215.79,110.31) .. controls (215.79,107.88) and (217.76,105.9) .. (220.2,105.9) .. controls (222.64,105.9) and (224.61,107.88) .. (224.61,110.31) .. controls (224.61,112.75) and (222.64,114.73) .. (220.2,114.73) .. controls (217.76,114.73) and (215.79,112.75) .. (215.79,110.31) -- cycle ;
\draw    (277.44,64.07) -- (277.2,63.77) ;
\draw [shift={(275.96,62.2)}, rotate = 51.7] [color={rgb, 255:red, 0; green, 0; blue, 0 }  ][line width=0.75]    (6.56,-2.94) .. controls (4.17,-1.38) and (1.99,-0.4) .. (0,0) .. controls (1.99,0.4) and (4.17,1.38) .. (6.56,2.94)   ;
\draw    (276.55,155.79) ;
\draw [shift={(275.61,156.77)}, rotate = 314.08] [color={rgb, 255:red, 0; green, 0; blue, 0 }  ][line width=0.75]    (6.56,-2.94) .. controls (4.17,-1.38) and (1.99,-0.4) .. (0,0) .. controls (1.99,0.4) and (4.17,1.38) .. (6.56,2.94)   ;

\draw    (215.79,110.31) -- (200.71,110.31) ;
\draw    (83.55,54.97) ;
\draw [shift={(82.43,56.06)}, rotate = 315.69] [color={rgb, 255:red, 0; green, 0; blue, 0 }  ][line width=0.75]    (6.56,-2.94) .. controls (4.17,-1.38) and (1.99,-0.4) .. (0,0) .. controls (1.99,0.4) and (4.17,1.38) .. (6.56,2.94)   ;
\draw    (150.14,110.35) -- (133.41,110.35) ;
\draw  [draw opacity=0][dash pattern={on 0.84pt off 2.51pt}] (79.35,161.87) .. controls (62.25,147.7) and (52,129.65) .. (52,110) .. controls (52,64.45) and (107.07,27.52) .. (175,27.52) .. controls (242.93,27.52) and (298,64.45) .. (298,110) .. controls (298,129.35) and (288.07,147.14) .. (271.43,161.21) -- (175,110) -- cycle ; \draw  [dash pattern={on 0.84pt off 2.51pt}] (79.35,161.87) .. controls (62.25,147.7) and (52,129.65) .. (52,110) .. controls (52,64.45) and (107.07,27.52) .. (175,27.52) .. controls (242.93,27.52) and (298,64.45) .. (298,110) .. controls (298,129.35) and (288.07,147.14) .. (271.43,161.21) ;  
\draw  [dash pattern={on 4.5pt off 4.5pt}]  (190.33,110.75) -- (161.33,110.75) ;

\draw (29.28,156) node [anchor=north west][inner sep=0.75pt]  [font=\large]  {$\alpha _{N+2}$};
\draw (45.27,55.58) node [anchor=north west][inner sep=0.75pt]  [font=\large,rotate=-0.45]  {$\alpha _{0}$};
\draw (120.6,85.08) node [anchor=north west][inner sep=0.75pt]  [font=\large]  {$\alpha _{1}$};
\draw (169.61,40.38) node [anchor=north west][inner sep=0.75pt]  [font=\large,rotate=-0.07]  {$\pi _{3}$};
\draw (65.61,116.01) node [anchor=north west][inner sep=0.75pt]  [font=\large,rotate=-270.13]  {$\pi _{1}$};
\draw (284.19,103.68) node [anchor=north west][inner sep=0.75pt]  [font=\large,rotate=-90.13]  {$\pi _{2}$};
\draw (282.86,155.59) node [anchor=north west][inner sep=0.75pt]  [font=\large]  {$\alpha _{N+1}$};
\draw (282.87,55.2) node [anchor=north west][inner sep=0.75pt]  [font=\large,rotate=-0.45]  {$\alpha _{N}$};
\draw (193.8,85.1) node [anchor=north west][inner sep=0.75pt]  [font=\large]  {$\alpha _{N - 1}$};

\end{tikzpicture}
    \caption{Dynkin diagram $\Gamma(R)$ of type $R = D_{N+2}^{(1)}$}
    \label{fig:DN2_Dyn}
\end{figure}

Let $N \geq 3$ and let $C(R)=(c_{ij})$ be the generalised Cartan matrix of type $R=D_{N+2}^{(1)}$, encoded by the Dynkin diagram in Figure~\ref{fig:DN2_Dyn}.
\hspace{-6mm}
We introduce the multiplicative root variables $a_i$, $i=0,\dots,N+2$, associated with the simple roots $\alpha_i$ by
\begin{align}
    &&
    a_i
    &:= \exp\br{\alpha_i}
    &
    (i = 0, \dots, N + 2)
    .
    &&
\end{align}
Then the action \eqref{eq:refl} of $W$ on them becomes \eqref{eq:refl_mult},
\begin{align}
    s_i (a_j)
    &= a_j \, a_i^{- c_{ij}}
    .
\end{align}

Let $\pi_1$, $\pi_2$, and $\pi_3$ be the transformations associated with the automorphisms of the Dynkin diagram shown~in~Figure~\ref{fig:DN2_Dyn}. Their action on the root variables is given by
\begin{gather}
    \notag
    \begin{aligned}
    \pi_1(a_0)
    &= a_{N+2}^{-1}
    ,
    &&&
    \pi_1(a_{N + 2})
    &= a_0^{-1}
    ,
    &&&
    \pi_1(a_i)
    &= a_{i}^{-1}
    \qquad
    (i = 1, \dots, N + 1),
    \end{aligned}
    \\[2mm]
    \notag
    \begin{aligned}
    \pi_2(a_{N})
    &= a_{N+1}^{-1}
    ,
    &&&
    \pi_2(a_{N + 1})
    &= a_{N}^{-1}
    ,
    &&&
    \pi_2(a_i)
    &= a_{i}^{-1}
    \qquad
    (i = 0, \dots, N - 1; N+2),
    \end{aligned}
    \\[-2mm]
    \label{eq:D2N3_pi_al}
    \\[-2mm]
    \notag
    \begin{aligned}
    \pi_3(a_{0})
    &= a_{N}^{-1}
    ,
    &&&
    \pi_3(a_{N})
    &= a_{0}^{-1}
    ,
    &&&
    \pi_3(a_i)
    &= a_{N - i}^{-1}
    \qquad
    (i = 1, \dots, N - 1),
    \end{aligned}
    \\[1mm]
    \notag
    \begin{aligned}
    \pi_3(a_{N + 2})
    &= a_{N + 1}^{-1}
    ,
    &&&
    \pi_3(a_{N + 1})
    &= a_{N + 2}^{-1}
    .
    \end{aligned}
\end{gather}
In particular,
\begin{align}
    \pi_2
    &=
    \pi_3\pi_1\pi_3.
\end{align}
Here and below, compositions of transformations are understood to act from right to left.

These formulas, together with \eqref{eq:refl_mult}, define a representation of the extended affine Weyl group $\widetilde W(D_{N+2}^{(1)})$ on the field of rational functions $\mathbb C(a)=\mathbb C(a_0,\dots,a_{N+2})$.

The group
\begin{align}
    \widetilde W(D_{N+2}^{(1)})
    &= \abr{
    s_0, \dots, s_{N + 2} \,\, | \,\,
    \pi_1, \pi_2, \pi_3
    }
\end{align}
has the fundamental relations \eqref{eq:W_rel} together with
\begin{gather}
    \label{eq:fundrel_pi}
    \begin{aligned}
    \pi_k^2 &= 1,
    &&&&&
    (\pi_1\pi_2)^2 &= 1,
    &&&&&
    \pi_k s_i 
    &= s_{\pi_k(i)}\pi_k
    &&&&&
    (k = 1, 2, 3)
    ,
    \end{aligned}
\end{gather}
where the actions of $\pi_k$ on the indices are determined by the corresponding diagram automorphisms.

We also introduce the multiplicative null-root parameter
\begin{align}
    \label{eq:DN2_q}
    q
    &:= a_0 \, a_{N+2} \, \br{a_1 \, \dots \, a_{N - 1}}^2 \, a_{N} a_{N+1},
\end{align}
which is invariant under the affine Weyl group action,
\begin{align}
    s_i(q)
    &=
    q.
\end{align}

\subsection{Case \texorpdfstring{$W(D_{N+2}^{(1)})$}{WDN2}}
\label{sec:birrepW}

To proceed with the extension of this birational representation, it is convenient to introduce the notation
\begin{gather}
    \begin{aligned}
    u_1
    &= a_1 a_0^{-\frac12} a_{N+2}^{\frac12}
    ,
    &&&
    v_1
    &= a_1 a_0^{\frac12} a_{N+2}^{-\frac12}
    ,
    &&&
    u_i
    &= v_i = a_i
    \qquad
    (i = 2, \dots, N - 2),
    \end{aligned}
    \\[-2mm]
    \label{eq:D2N3_uv}
    \\[-2mm]
    \begin{aligned}
    u_{N - 1}
    &= a_{N - 1} a_{N}^{-\frac12} a_{N + 1}^{\frac12}
    ,
    &&&
    v_{N - 1}
    &= a_{N - 1} a_{N}^{\frac12} a_{N + 1}^{-\frac12}
    .
    \end{aligned}
\end{gather}

Let $\mathcal{K}\br{a, {\rm f}}$ be the skew field generated by the non-commutative elements $f_0,\dots,f_N$ over the above parameter field. We first consider the extension of the birational representation of the affine Weyl~group~$W$.

\begin{thm}
\label{thm:s}
The following transformations define an extended birational representation of the affine Weyl group $W(D_{N+2}^{(1)})$ on $\mathcal K(a,{\rm f})$:
\begin{gather}
    \label{eq:D2N3_s1}
    \begin{aligned}
    s_1 (f_0)
    &= a_1 f_0 \br{f_1 + v_1^{-1}} \br{f_1 + u_1}^{-1}
    ,
    &&&&&
    s_1 (f_2)
    &= a_1^{-1} \br{f_1 + u_1} \br{f_1 + v_1^{-1}}^{-1} f_2
    ,
    \end{aligned}
    \\[1mm]
    \label{eq:D2N3_sN1}
    s_{N - 1} (f_{N - 2})
    = a_{N - 1} \, f_{N - 2} \, \br{f_{N - 1} + v_{N - 1}^{-1}} \br{f_{N - 1} + u_{N - 1}}^{-1},
    \\[1mm]
    \label{eq:D2N3_sN2}
    s_{N - 1} (f_{N})
    = a_{N - 1}^{-1} \, \br{f_{N - 1} + u_{N - 1}} \br{f_{N - 1} + v_{N - 1}^{-1}}^{-1} \, f_{N};
    \\[1mm]
    \label{eq:D2N3_s2}
    \begin{aligned}
    s_i (f_{i - 1})
    &= f_{i - 1} \, \br{a_i \, f_i + 1} \br{f_i + a_i}^{-1}
    ,
    &
    s_i (f_{i + 1})
    &= \br{f_i + a_i} \br{a_i f_i + 1}^{-1} \, f_{i + 1} 
    &
    (i = 2, \dots, N - 2)
    .
    \end{aligned}
\end{gather}
The remaining generators act trivially on the $f_j$ unless their action is specified above.
\end{thm}
\begin{proof}
The fundamental relations \eqref{eq:W_rel} are verified by direct substitution into the formulas \eqref{eq:D2N3_s1}, \eqref{eq:D2N3_sN1}, \eqref{eq:D2N3_sN2}, and~\eqref{eq:D2N3_s2}, using the transformations of the parameters in \eqref{eq:refl_mult}.
\end{proof}

We next consider the multiplicative invariants of this action.
\begin{prop}
\label{thm:int}
The following elements are $W$-invariant{\rm{:}}
\begin{gather}
    \label{eq:int_even}
    \begin{aligned}
    I 
    &= f_0 \, f_1 \, \dots \, f_N
    &&&&
    (N\ \text{even}),
    \end{aligned}
    \\[2mm]
    \label{eq:int_odd}
    \begin{aligned}
    I_1 
    &= f_0 \, f_2 \, \dots \, f_{N - 1},
    &&&
    I_2 
    &= f_1 \, f_3 \, \dots \, f_N
    &&&&
    (N\ \text{odd}).
    \end{aligned}
\end{gather}
\end{prop}
\begin{proof}
The invariance follows by multiplying the images of the corresponding factors under every $s_k$. In each case, the adjacent factors introduced by the transformations cancel in the~prescribed~order.
\end{proof}

\medskip
\subsection{Case \texorpdfstring{$\widetilde W(D_{2m+3}^{(1)})$}{WD2m3}}
\label{sec:birrepW_ext}
We now turn to the extension of this birational action to $\widetilde W(D_{N+2}^{(1)})$. According to \cite{masuda2015q}, in the commutative case, the action of the generators $\pi_k$ on the elements $f_j$ is given by
\begin{gather}
    \label{eq:DN2_p}
    \begin{aligned}
    \pi_1(f_{2i})
    &= f_{2i}^{-1}
    &&&&&
    (i 
    &= 0, \dots, \lfloor \tfrac{N}{2}\rfloor
    )
    ,
    &&&&&
    \pi_2 (f_{2i + 1})
    &= f_{2i + 1}^{-1}
    &&&&&
    (i 
    &= 0, \dots, \lfloor \tfrac{N - 1}{2}\rfloor
    )
    ,
    \end{aligned}
    \\[2mm]
    \begin{aligned}
    \pi_3 (f_j)
    &= f_{N-j}^{-1}
    &&&&&
    (j = 0, \dots, N)
    .
    \end{aligned}
\end{gather}
A straightforward extension of these formulas to the non-commutative setting does not, in general, satisfy the relations
\begin{align}
    \pi_k s_i
    &=
    s_{\pi_k(i)}\pi_k
\end{align}
from \eqref{eq:fundrel_pi}. In particular, for $N = 3$, $\pi_1 s_1 \neq s_1 \pi_1$ and $\pi_2 s_2 \neq s_2 \pi_2$\footnote{We note that the verification of these relations was overlooked in \cite{bobrova2025non}.}. Therefore, the action of the diagram automorphisms must be modified. One possible modification is obtained by conjugating the elements $f_j$ by suitable non-commutative products, whose conjugation action becomes trivial in the commutative limit. For this purpose, we define the ordered product
\begin{align}
    \label{eq:DN2_C}
    C_i
    &:= f_{2i+2} \, f_{2i+4} \, 
    \dots \,
    f_{2\lfloor \tfrac{N}{2}\rfloor},
\end{align}
where an empty product is understood to be equal to $1$. We also introduce the multiplicative commutators
\begin{align}
    \label{eq:DN2_Iij}
    &&&&
    I_{ij}
    &:=
    f_if_jf_i^{-1}f_j^{-1}
    &&&
    (i, j = 0, \dots, N)
    .
    &&&&
\end{align}
Note that $I_{ij} = I_{ji}^{-1}$. We first investigate the fundamental relations satisfied by the modified transformations. 
\begin{prop}
\label{prop:pi_formulas}
Let $N \geq 3$ be odd, and set $P:= f_1 \, f_3 \, \cdots \, f_{N-2}$. Consider the transformations defined by
\begin{gather}
    \label{eq:DN2_pi1}
    \begin{aligned}
    \pi_1(f_{2i})
    &=
    C_i^{-1} \, f_{2i}^{-1} \, C_i
    &
    (i 
    &= 0, \dots, \lfloor \tfrac{N}{2}\rfloor
    ),
    &&&
    \pi_1(f_{2i+1})
    &=
    C_i^{-1} \, f_{2i+1} \, C_i
    &
    (i 
    &= 0, \dots, \lfloor \tfrac{N - 2}{2}\rfloor
    ),
    \end{aligned}
    \\[2mm]
    \label{eq:DN2_pi3}
    \begin{aligned}
    \pi_1(f_N)
    &=
    \pi_1(P)^{-1} \, P \, f_N;
    &&&&&
    \pi_3(f_j)
    &= f_{N-j}^{-1}
    &&&
    (j = 0, \dots, N)
    ,
    &&
    \end{aligned}
\end{gather}
and $\pi_2 = \pi_3 \pi_1 \pi_3$.  They are involutions and satisfy the mixed relations with the simple reflections $s_i$ given in Theorem {\rm\ref{thm:s}}.  Moreover, if the elements $I_{ij}$ are central, then $\br{\pi_1\pi_2}^2 = 1$. 
\end{prop}
\begin{proof}
First, note that $\pi_1(C_i)=C_i^{-1}$. Substituting this identity into \eqref{eq:DN2_pi1}, we obtain $\pi_1^2(f_j)=f_j$ for $j=0,\ldots,N-1$. Furthermore,
\begin{align}
    \pi_1^2(f_N)
    = P^{-1} \pi_1(P) \pi_1(P)^{-1} P f_N
    = f_N.
\end{align}
Thus, $\pi_1^2=1$. The relation $\pi_3^2=1$ follows directly from \eqref{eq:DN2_pi3}, while $\pi_2^2=1$ follows from the definition of $\pi_2$.

The mixed relations $\pi_k s_i=s_{\pi_k(i)}\pi_k$ are verified by direct substitution of \eqref{eq:D2N3_s1}--\eqref{eq:DN2_pi3}, taking into account the corresponding transformations of the parameters. Note that these relations hold without any assumptions. 

It remains to verify the commutativity of $\pi_1$ and $\pi_2$. Due to the centrality of the elements $I_{ij}$, we have
\begin{align}
    \label{eq:Iij_kl}
    &&
    f_i^k f_j^l f_i^{-k} f_j^{-l}
    &= I_{ij}^{kl},
    &
    k,l
    &\in\mathbb Z.
    &&
\end{align}
Hence, the formulas \eqref{eq:DN2_pi1} yield
\begin{align}
    \pi_1(f_{2i})
    &= \br{\prod_{l=i+1}^{m} I_{2i,2l}^{-1}}
    f_{2i}^{-1},
    &
    \pi_1(f_{2i+1})
    &= \br{\prod_{l=i+1}^{m} I_{2i+1,2l}} f_{2i+1},
    &
    \pi_1(f_N)
    &= \br{
        \prod_{i=0}^{m-1}
        \prod_{l=i+1}^{m} I_{2i+1,2l}^{-1}
    } f_N.
\end{align}
Similarly, using $\pi_2=\pi_3\pi_1\pi_3$, we obtain
\begin{align}
    \pi_2(f_0)
    &= \br{
        \prod_{i=1}^{m}
        \prod_{l=0}^{i-1} I_{2i,2l+1}
    } f_0,
    &
    \pi_2(f_{2i+1})
    &= \br{
        \prod_{l=0}^{i-1} I_{2i+1,2l+1}
    } f_{2i+1}^{-1},
    &
    \pi_2(f_{2i})
    &= \br{
        \prod_{l=0}^{i-1} I_{2i,2l+1}
    } f_{2i}
    .
\end{align}
In particular,
\begin{align}
    \label{eq:Iij_kl_pi12}
    \pi_1(I_{ij})
    &= \pi_2(I_{ij})
    = I_{ij}^{(-1)^{i+j}}.
\end{align}
Substituting these identities into the formulas above and taking into account that $I_{ij} \in \mathcal{Z} \br{\mathcal{R}}$, we obtain
\begin{align}
    &&
    \pi_1\pi_2(f_j)
    &= \pi_2\pi_1(f_j)
    &
    (j 
    &= 0,\ldots,N).
    &&
\end{align}
Thus, $(\pi_1\pi_2)^2=1$, and all the fundamental relations \eqref{eq:fundrel_pi} are satisfied.
\end{proof}

\begin{rem}
The case of even $N$ requires a separate construction of the diagram automorphisms and will not be considered here.
\end{rem}

The centrality of the elements $I_{ij}$ is sufficient for the verification of the fundamental relations, but does not, in general, ensure that the transformations respect the defining commutation relations of a skew field. To obtain a realization of the extended birational representation on such a skew field, we next investigate the action of the generators $s_k$ and $\pi_l$ on the elements $I_{ij}$.
In contrast to $I$, $I_1$, and $I_2$ given in Proposition~\ref{thm:int}, the multiplicative commutators $I_{ij}$ are, in general, not preserved under the $W$-action. Namely, we have 
\begin{prop}
\label{thm:Iij_s}
For both even and odd $N \geq 3$, the generators $s_k$ given in Theorem~{\rm\ref{thm:s}} act on the multiplicative commutators $I_{ij}$~as~follows.
\begin{enumerate}
\item[\rm{(i)}] 
For $k=2,\ldots,N-2$,
\begin{equation}
\begin{aligned}
    s_k(I_{k-1,k})
    &=
    I_{k-1,k},
    \\[2mm]
    s_k(I_{k,k+1})
    &=
    (f_k+a_k)(a_k f_k+1)^{-1}
    I_{k,k+1}
    (a_k f_k+1)(f_k+a_k)^{-1},
    \\[2mm]
    s_k(I_{k-1,k+1})
    &=
    f_{k-1}f_{k+1}
    (f_k+a_k)(a_k f_k+1)^{-1}
    f_{k-1}^{-1}f_{k+1}^{-1}
    (a_k f_k+1)(f_k+a_k)^{-1},
    \\[2mm]
    s_k(I_{k-1,j})
    &=
    f_{k-1}
    (a_k f_k+1)(f_k+a_k)^{-1}
    f_j
    (f_k+a_k)(a_k f_k+1)^{-1}
    f_{k-1}^{-1}f_j^{-1},
    \\[2mm]
    s_k(I_{k+1,j})
    &=
    (f_k+a_k)(a_k f_k+1)^{-1}
    I_{k+1,j} f_j
    (a_k f_k+1)(f_k+a_k)^{-1}
    f_j^{-1},
\end{aligned}
\end{equation}
where $j\neq k-1,k,k+1$ in the last two formulas.

\item[\rm{(ii)}] 
For $k=1,N-1$,
\begin{equation}
\begin{aligned}
    s_k(I_{k-1,k})
    &=
    I_{k-1,k},
    \\[2mm]
    s_k(I_{k,k+1})
    &=
    (f_k+u_k)(f_k+v_k^{-1})^{-1}
    I_{k,k+1}
    (f_k+v_k^{-1})(f_k+u_k)^{-1},
    \\[2mm]
    s_k(I_{k-1,k+1})
    &=
    f_{k-1}f_{k+1}
    (f_k+u_k)(f_k+v_k^{-1})^{-1}
    f_{k-1}^{-1}f_{k+1}^{-1}
    (f_k+v_k^{-1})(f_k+u_k)^{-1},
    \\[2mm]
    s_k(I_{k-1,j})
    &=
    f_{k-1}
    (f_k+v_k^{-1})(f_k+u_k)^{-1}
    f_j
    (f_k+u_k)(f_k+v_k^{-1})^{-1}
    f_{k-1}^{-1}f_j^{-1},
    \\[2mm]
    s_k(I_{k+1,j})
    &=
    (f_k+u_k)(f_k+v_k^{-1})^{-1}
    I_{k+1,j} f_j
    (f_k+v_k^{-1})(f_k+u_k)^{-1}
    f_j^{-1},
\end{aligned}
\end{equation}
where $j\neq k-1,k,k+1$ in the last two formulas.

\item[\rm{(iii)}] 
For $k=1,\ldots,N-1$ and $i,j\neq k-1,k+1$, 
\begin{align}
    s_k(I_{ij})=I_{ij}.
\end{align}

\item[\rm{(iv)}] 
The elements $I_{ij}$ are invariant under the action of $s_0$, $s_N$, $s_{N+1}$, and $s_{N+2}$.
\end{enumerate}

The action on the remaining multiplicative commutators is determined by the relation $s_k(I_{ji})=s_k(I_{ij})^{-1}$ and the identity $I_{ii}=1$. 
\end{prop}

\begin{proof}
The formulas follow by direct substitution of the $s_k$-action into the definition of $I_{ij}$, taking into account that ``rational'' functions of the same element with central coefficients commute with~each~other.
\end{proof}

Proposition~\ref{thm:Iij_s} gives sufficient conditions for the invariance of the multiplicative commutators under the simple reflections. 

\begin{corl}
\label{thm:Iij_W}
Let $I_{ij}$ be central and, for $k=1,\ldots,N-1$, satisfy the following conditions{\rm:}
\begin{align}
    \label{eq:Iij_cond}
    &&
    I_{k-1,k}
    &=I_{k,k+1},
    &
    I_{kj}
    &=1
    &
    (j\neq k-1,k,k+1).
    &&
\end{align}
Then the elements $I_{ij}$ are $W$-invariant. In particular, the elements $f_j$ satisfy the commutation relations
\begin{gather}  
    \label{eq:fij_rel1}
    \begin{aligned}
    f_j f_{j+1}
    &= I_{01} f_{j+1} f_j
    &&&&&
    (j = 0, \dots, N-1),
    \end{aligned}
    \\[2mm]
    \label{eq:fij_rel2}
    \begin{aligned}
    f_i f_j
    &=
    f_j f_i,
    &&&&&&&
    (\abs{i-j}
    >1, 
    \,\,
    \pbr{i,j}
    \neq \pbr{0,N}
    ).
    \end{aligned}
\end{gather}
\end{corl}

\begin{proof}
Due to the centrality of the elements $I_{ij}$, the multiplicative commutators $I_{k-1,k}$ and $I_{k,k+1}$ are invariant under the action of $s_k$. Moreover, since the elements $I_{ij}$ are central and conditions \eqref{eq:Iij_cond} hold, we have
\begin{align}
    f_k \br{f_{k-1}f_{k+1}}
    &= I_{k-1,k}^{-1} f_{k-1} f_k f_{k+1}
    = I_{k-1,k}^{-1} I_{k,k+1}
    f_{k-1} f_{k+1} f_k
    = \br{f_{k-1}f_{k+1}} f_k.
\end{align}
Furthermore, the condition $I_{kj}=1$ yields
\begin{align}
    &&
    f_k f_j
    &=
    f_j f_k
    &
    (j &\neq k-1,k,k+1)
    .
    &&
\end{align}
Thus, the elements $f_{k-1}f_{k+1}$ and $f_j$, where $j\neq k-1,k,k+1$, commute with ``rational'' functions of $f_k$ with central coefficients. Substituting these relations into the formulas given in Proposition~\ref{thm:Iij_s} and taking into account the centrality of the elements $I_{ij}$, we obtain
\begin{align}
    s_k(I_{ij})
    &=
    I_{ij}.
\end{align}
Hence, the elements $I_{ij}$ are $W$-invariant.

Furthermore, conditions \eqref{eq:Iij_cond} imply that
\begin{align}
    I_{01}
    = I_{12}
    = \dots
    = I_{N-1,N}.
\end{align}
The commutation relations for the elements $f_j$ then follow from the definition of $I_{ij}$ and $I_{ij}^{-1}=I_{ji}$.
\end{proof}

We next consider the action of the diagram automorphisms on the multiplicative commutators.
\begin{prop}
\label{thm:Iij_pi}
Let $I_{ij}$ be central and let the generators $\pi_k$ be given in Proposition~{\rm\ref{prop:pi_formulas}}. Then,
\begin{align}
    \label{eq:pi_Iij}
    &&
    \pi_1(I_{ij}) 
    &= \pi_2(I_{ij}) 
    = I_{ij}^{(-1)^{i+j}},
    &
    \pi_3(I_{ij}) 
    &= I_{N-i,N-j}.
    &&
\end{align}
\end{prop}
\begin{proof}
Recall that the fact $I_{ij} \in \mathcal{Z}\br{\mathcal{R}}$ yields \eqref{eq:Iij_kl}:
\begin{align}
    &&
    f_i^k f_j^l f_i^{-k} f_j^{-l}
    &= I_{ij}^{kl},
    &
    k,l &\in \mathbb{Z}.
    &&
\end{align}
Hence, as stated in \eqref{eq:Iij_kl_pi12}, $\pi_1(I_{ij}) = \pi_2(I_{ij}) = I_{ij}^{(-1)^{i+j}}$, while the action of $\pi_3$ follows directly from \eqref{eq:DN2_pi3}.
\end{proof}

Combining Corollary~\ref{thm:Iij_W} and Proposition~\ref{thm:Iij_pi}, we obtain a class of commutation relations compatible with the action of all the generators of $\widetilde W$.

To realize this action on a skew field, we recall that a quantum torus is a Noetherian domain and, hence, admits a skew field of fractions. Moreover, a \textit{quantum torus is simple} if its center coincides with its coefficient field (see, e.g. Proposition 2.1 in~\cite{goodearl2024binomial}).
In this case, any unital homomorphism from the quantum torus to its skew field of fractions is injective and, therefore, extends to an endomorphism of the latter.

We will use these facts to construct an extended birational representation of $\widetilde W$ on the skew field of fractions of the quantum torus with two independent central parameters $\kappa:=I_{01}$ and $\lambda:=I_{0N}$.

\begin{thm}
\label{thm:pi}
Let $N\geq 3$ be odd, $\kappa$, $\lambda$ be independent central parameters, and $I_{ij}$ satisfy the identities
\begin{gather}
    \label{eq:comm_rel_ext}
    \begin{gathered}
    \begin{aligned}
    I_{i,i+1}
    &= \kappa 
    &&&&&&
    (i = 0, \dots, N-1)
    ,
    &&&&&
    I_{0N}
    &= \lambda
    ,
    \end{aligned}
    \\[2mm]
    \begin{aligned}
    I_{ij}
    &=1 
    &&&&&&
    (0 \leq i < j \leq N, \,\, 
    j - i > 1, \,\,
    \pbr{i,j} \neq \pbr{0,N})
    .
    \end{aligned}
    \end{gathered}
\end{gather}
Then the transformations given in Theorem~{\rm\ref{thm:s}} and Proposition~{\rm\ref{prop:pi_formulas}} define an extended birational representation of the extended affine Weyl group $\widetilde W(D_{N+2}^{(1)})$ {on the skew field of fractions of the quantum torus.}
\end{thm}
\begin{proof}
By Corollary~\ref{thm:Iij_W}, the simple reflections preserve the elements $I_{ij}$. Furthermore, Proposition~\ref{thm:Iij_pi} implies that the diagram automorphisms preserve the form of the commutation relations \eqref{eq:comm_rel_ext}, taking into account their action on $\kappa$ and $\lambda$. Thus, the images of the generators satisfy the defining relations of the quantum~torus.

Let us show that the center of this quantum torus coincides with its coefficient field. Indeed, a Laurent monomial $f_0^{r_0} f_1^{r_1}\dots f_N^{r_N}$, $r_i\in\mathbb{Z}$  is central if and only if
\begin{align}
    &&
    \kappa^{r_1} \, \lambda^{r_N}
    &= 1,
    &&&
    \kappa^{r_{i+1} - r_{i-1}}
    &= 1
    && 
    (i = 1, \dots, N-1),
    &&&
    \lambda^{-r_0} \, \kappa^{-r_{N-1}}
    &= 1.
    &&
\end{align}
Since $\kappa$ and $\lambda$ are independent central parameters, these identities imply that $r_i = 0$ for every $i=0, \dots, N$. Taking into account that the ordered Laurent monomials form a basis of the quantum torus, we conclude that its center coincides with its coefficient field. Hence, the quantum torus is simple, and the homomorphisms induced by the generators $s_k$ and $\pi_l$ extend to endomorphisms of its skew field of fractions. The involutivity relations imply that these endomorphisms are automorphisms.

Finally, by Theorem~\ref{thm:s} and Proposition~\ref{prop:pi_formulas}, all the fundamental relations are satisfied.
\end{proof}

Under the commutation relations \eqref{eq:comm_rel_ext}, the action of the diagram automorphisms admits a simpler form, which will be used in the construction of the corresponding discrete dynamics.
\begin{corl}
\label{cor:pi_simplified}
Under the assumptions of Theorem~{\rm\ref{thm:pi}}, the action of $\pi_1$ and $\pi_2$ reads as
\begin{gather}
    \begin{aligned}
    \pi_1(f_{2i})
    &= f_{2i}^{-1} 
    &&
    (i = 0, \dots, \lfloor \tfrac{N}{2} \rfloor)
    ,
    &
    \pi_1(f_{2i+1})
    &= \kappa \, f_{2i+1} 
    &&
    (i = 0, \dots, \lfloor\tfrac{N-2}{2}\rfloor)
    ,
    &
    \pi_1(f_N)
    &= \kappa^{-\frac{N-1}{2}} \, f_N;
    \end{aligned}
    \\[2mm]
    \begin{aligned}
    \pi_2(f_0)
    &= \kappa^{-\frac{N-1}{2}} \, f_0,
    &
    \pi_2(f_{2i})
    &= \kappa \, f_{2i} 
    && 
    (i = 1, \dots, \lfloor \tfrac{N}{2} \rfloor),
    &
    \pi_2(f_{2i+1})
    &= f_{2i+1}^{-1} 
    && 
    (i = 0, \dots, \lfloor \tfrac{N}{2} \rfloor).
    \end{aligned}
\end{gather}
\end{corl}
\begin{proof}
The formulas follow from the expressions for $\pi_1$ and $\pi_2$ given in the proof of Proposition~\ref{prop:pi_formulas} by substituting the commutation relations \eqref{eq:comm_rel_ext}.
\end{proof}

We finish this subsection by considering the action of the diagram automorphisms on the multiplicative invariants $I_1$ and $I_2$.
\begin{prop}
\label{thm:int_pi}
For odd $N$, the generators $\pi_1$, $\pi_2$, $\pi_3$ given in Proposition~{\rm\ref{prop:pi_formulas}} act on the elements $I_1$, $I_2$ from Proposition~{\rm\ref{thm:int}} as follows
\begin{gather}
    \label{eq:int_even_pi}
    \begin{aligned}
    \pi_1(I_1, I_2)
    &= \br{I_1^{-1}, I_2},
    &&&
    \pi_2(I_1, I_2)
    &= \br{I_1, I_2^{-1}},
    &&&
    \pi_3(I_1, I_2)
    &= \br{I_2^{-1}, \, I_1^{-1}}
    .
    \end{aligned}
\end{gather}
\end{prop}
\begin{proof}
A straightforward computation. 
\end{proof}

In contrast to the simple reflections, the diagram automorphisms do not, in general, preserve the elements $I_1$ and $I_2$. The normalization $I_1=I_2=1$ is, however, compatible with their action. This normalization and the corresponding reduction of the quantum torus will be considered in Section~\ref{sec:qPVIm}.

\begin{corl}
\label{thm:norm}
The normalization conditions $I_1=I_2=1$ are preserved under the $\widetilde W$-action.
\end{corl}

\section{A \texorpdfstring{$q$}{q}-PVI hierarchy}
\label{sec:qPVIm}

In this section, we consider a family of systems of $q$-difference equations arising from the non-commutative extended birational representation of the extended affine Weyl group $\widetilde W(D_{N+2}^{(1)})$ constructed in Theorem~\ref{thm:pi}. Since the extended representation in the non-commutative setting has been established only for odd $N$, we restrict our discussion to this case.

\medskip
Consider the following translation $T$ in $\widetilde W(D_{2m+3}^{(1)})$:
\begin{align}
    \label{eq:T}
    &&
    T
    &= \pi_1 \pi_2 \br{
    s_m \, \dots \, s_1 s_0 
    } s_{2m+3} 
    \br{
    s_1 \dots s_{2m}
    } s_{2m+1} s_{2m+2}
    \br{s_{2m} \dots s_{m + 1}}
    ,
    &
    m \in \mathbb{N}
    .
    &&
\end{align}
Its iteration defines a discrete time evolution. The action on the parameters $a_i$ is given by
\begin{align}
    \label{eq:T_a}
    &&
    T\br{a_m, a_{m + 1}}
    &= \br{q \, a_m, q^{-1} \, a_{m + 1}},
    &
    q
    &:= a_0 \, a_{2m+3} \,
    \br{a_1 \, \dots \, a_{2m}}^2 \,
    a_{2m+1} a_{2m+2}
    ,
    &&
\end{align}
while the remaining parameters are invariant. In particular, $T$ preserves the multiplicative null-root $q$.
The ratio $t_m := a_m/a_{m+1}$ can be regarded as an independent variable evolving according to
\begin{align}
    T\br{t_m}
    &= q^2 \, t_m
    .
\end{align}

The action of the $T$-operator on the elements $f_j$ is determined by the extended birational representation given in Theorems~\ref{thm:s} and~\ref{thm:pi}. Thus, for each $m \in \mathbb N$, we obtain a system of $q$-difference equations
\begin{align}
    &&
    T(f_j)
    &= F_j({\rm f};a),
    &
    j&=0,\dots,2m+1,
    &&
\end{align}
together with the parameter evolution \eqref{eq:T_a}. Here $F_j({\rm f}; a) = F_j\br{f_0, \dots, f_{2m+1}; a_0, \dots, a_{2m+3}} \in \mathcal{K}(a,{\rm f})$. We next consider the reduction of these systems by imposing the normalization conditions given in Corollary~\ref{thm:norm}.

\medskip
In many multiplicative matrix systems, the multiplicative commutators are conserved quantities, while in the additive setting the usual commutators play a similar role (see Remark~\ref{rem:multaddint}). It is thus natural to consider the action of the translation $T$ on the elements $I_{ij}$. By Corollary~\ref{thm:Iij_W} and Proposition~\ref{thm:Iij_pi}, these elements are invariant under the $W$-action and the $\pi_1\pi_2$-action on the quantum skew field introduced in Theorem~\ref{thm:pi}. Hence, they are preserved under the discrete time evolution defined by~\eqref{eq:T}.

We first investigate the restrictions imposed by the normalization conditions $I_1=I_2=1$ on the commutation relations of this quantum torus. Under these conditions, the commutation relations \eqref{eq:fij_rel1}--\eqref{eq:fij_rel2} admit a cyclic form.

\begin{prop}
\label{thm:fij_cyclic}
Let $N=2m+1$, $m\geq 1$, and suppose that the elements $I_{ij}$ are central and satisfy the commutation relations \eqref{eq:Iij_cond}. Under the normalization conditions given in Corollary~{\rm\ref{thm:norm}}, we have
\begin{align}
    I_{N0}
    &=
    I_{01}
    =: \kappa.
\end{align}
Thus, the commutation relations \eqref{eq:fij_rel1}--\eqref{eq:fij_rel2} become cyclic:
\begin{align}
    \label{eq:fij_cyclic}
    &&&&
    f_j f_{j+1}
    &= \kappa \, f_{j+1} f_j,
    &&&
    f_i f_j
    &= f_j f_i
    &&&
    (j\not\equiv i \pm 1 \,\, 
    \br{\text{\rm mod } {N+1}}),
    &&&&
\end{align}
where the indices are taken modulo $N+1$.
\end{prop}

\begin{proof}
Consider the normalization conditions $I_1=I_2=1$. Due to the centrality of the elements $I_{ij}$, we~have
\begin{align}
    1
    &= f_0 I_2 f_0^{-1} I_2^{-1}
    = \br{I_{01} f_1}
    \br{I_{03} f_3}
    \dots
    \br{I_{0N} f_N}
    \br{f_1 f_3 \dots f_N}^{-1}
    = I_{01} I_{03} \dots I_{0N}
    = I_{01} I_{0N},
\end{align}
where the last equality follows from conditions \eqref{eq:Iij_cond}. Hence, $I_{01}=I_{N0}=I_{0N}^{-1}$, or, equivalently, $\lambda=\kappa^{-1}$.
\end{proof}

As a result, the normalization conditions reduce the two central parameters $\kappa$ and $\lambda$ of Theorem~\ref{thm:pi} to a single parameter $\kappa$. Since the relation $\lambda=\kappa^{-1}$ is compatible with the action of the generators $s_k$ and $\pi_l$, we can specialize the defining relations of the corresponding quantum torus and investigate its reduction under the normalization conditions $I_1=I_2=1$.

\begin{rem}
\label{rem:Iij_cyclic}
Under the assumptions of Proposition~\ref{thm:fij_cyclic}, the multiplicative commutators are determined by a single central element $\kappa$. Namely,
\begin{align}
    \label{eq:Iij_cyclic}
    I_{ij}
    &=
    \pbr{
    \kappa, \, \, j \equiv i + 1 \,\,  
    \br{\text{\rm mod }{N+1}}; \,\,
    \kappa^{-1}, \, \, j \equiv i - 1 \,\,  
    \br{\text{\rm mod }{N+1}}; \,\,
    1, \text{\rm otherwise}
    }
    .
\end{align}
It follows from Corollary~\ref{thm:Iij_W} and Proposition~\ref{thm:Iij_pi} that the action of the extended affine Weyl group on the multiplicative commutators is determined by its action on the element $\kappa$:
\begin{align}
    \label{eq:Wext_I01}
    &&
    s_k(\kappa)
    &= \kappa
    &
    (k = 0, \dots, N + 2),
    &&
    \pi_l(\kappa)
    &= \kappa^{-1},
    &
    (l = 1, 2, 3)
    .
    &&
\end{align}
Thus, although the elements $I_{ij}$ are, in general, not $\widetilde W$-invariant, the cyclic commutation relations \eqref{eq:fij_cyclic} are preserved under the $\widetilde W$-action. In particular, the commutative case corresponds to the specialization $\kappa=1$.
\end{rem}

Although the generators $\pi_l$ invert $\kappa$, the composition $\pi_1\pi_2$ preserves it. Together with the $W$-invariance of the multiplicative commutators, this yields the following result.

\begin{corl}
\label{thm:Iij_T}
Let the assumptions of Theorem~{\rm\ref{thm:pi}} be satisfied. Then the elements $I_{ij}$ are $T$-invariant{\rm:}
\begin{align}
    \label{eq:T_Iij}
    T(I_{ij})
    &=
    I_{ij}.
\end{align}
In particular, under the normalization conditions given in Corollary~{\rm\ref{thm:norm}}, the cyclic commutation relations~\eqref{eq:fij_cyclic} are preserved under the discrete time evolution defined by the translation $T$.
\end{corl}

\begin{proof}
The first part follows directly from the decomposition \eqref{eq:T} of the translation $T$, Corollary~\ref{thm:Iij_W}, and Proposition~\ref{thm:Iij_pi}. The second part follows from Proposition~\ref{thm:fij_cyclic}.
\end{proof}

\begin{rem}
\label{rem:multaddint}
The multiplicative commutators can be regarded as multiplicative analogs of the additive commutators. Namely, if $f_j = 1 + \varepsilon \, x_j + O(\varepsilon^2)$, we obtain
\begin{align}
    I_{ij}
    &= 1 + \varepsilon^2 \br{x_i \, x_j - x_j \, x_i}
    + O (\varepsilon^3).
\end{align}
Thus, under the limit $\varepsilon \to 0$, the multiplicative commutators give rise to the additive commutators
\begin{align}
    \hat I_{ij}
    &= x_i \, x_j - x_j \, x_i.
\end{align}
\end{rem}

\begin{rem}
\label{rem:ncvsc}
The conditions \eqref{eq:Iij_cond}, together with the normalization conditions $I_1=I_2=1$, do not lead to the commutativity of the elements $f_j$.
Indeed, consider the quantum torus generated by the invertible elements $f_0,\dots,f_{2m-1}$  with the defining relations~\eqref{eq:fij_cyclic}.
Setting
\begin{align}
    &&
    f_{2m}
    &=(f_0 f_2\dots f_{2m-2})^{-1},
    &
    f_{2m+1}
    &=(f_1 f_3\dots f_{2m-1})^{-1},
    &&
\end{align}
we obtain the normalization conditions $I_1=I_2=1$. Moreover, by direct computations, one verifies that the elements $f_0,\dots,f_{2m+1}$ satisfy the cyclic commutation relations \eqref{eq:fij_cyclic}.
Thus, the central parameter $\kappa$ remains unrestricted by the normalization conditions. For $\kappa\neq 1$, the resulting algebra is non-commutative, while the commutative case corresponds to $\kappa=1$.
\end{rem}
\medskip

The above construction gives a realization of the normalized system on the skew field of fractions of a quantum torus with $2m$ generators. By considering the translation operator $T$, we obtain a family of non-commutative discrete dynamical systems. We refer to the resulting family of systems as the \textit{non-commutative $q$-Painlevé VI hierarchy}, since its first member, corresponding to $m=1$, contains a non-commutative analog of the $q$-Painlevé VI equation \cite{jimbo1996q}. For $\kappa\neq 1$, the systems are genuinely non-commutative, while the specialization $\kappa=1$ yields their commutative counterparts \cite{masuda2015q}. More precisely, we have 

\begin{thm}
\label{thm:qPVI_hierarchy}
Let $N=2m+1$, where $m\in\mathbb{N}$, and consider the elements $f_0,\dots,f_{2m+1}$ of the reduced quantum skew field constructed above, satisfying the normalization conditions
\begin{align}
    &&
    I_1
    &= f_0 f_2 \dots f_{2m} = 1,
    &
    I_2
    &= f_1 f_3 \dots f_{2m+1} = 1,
    &&
\end{align}
together with the cyclic commutation relations
\begin{align}
    &&
    f_j f_{j+1}
    &= \kappa \, f_{j+1} f_j,
    &&&
    f_i f_j
    &= f_j f_i
    &
    (j \not\equiv i \pm 1 \,\,
    \br{\text{\rm mod } {2m+2}}),
    &&
\end{align}
where $\kappa\in\mathcal{Z}(\mathcal{R})$ is an indeterminate central parameter and the indices are taken modulo $2m+2$. Then the translation $T$ given in \eqref{eq:T} defines a non-commutative discrete dynamical system of order $2m$
\begin{align}
    &&
    T(f_j)
    &= F_j({\rm f};a),
    &
    j&=0,\dots,2m+1,
    &&
\end{align}
with the parameter evolution \eqref{eq:T_a}. Moreover, the normalization conditions and the cyclic commutation relations are preserved under the $T$-action. In particular,
\begin{align}
    &&
    T(I_1)
    &= I_1,
    &
    T(I_2)
    &= I_2,
    &
    T(\kappa)
    &= \kappa.
    &&
\end{align}
We call the resulting family of systems the \textit{non-commutative sixth $q$-Painlevé hierarchy}.
\end{thm}

\begin{proof}
The transformations defining the extended birational representation in Theorem~\ref{thm:pi} preserve the commutation relations with $\lambda=\kappa^{-1}$ as well as the normalization conditions $I_1=I_2=1$. Hence, they induce substitutions on the generators of the reduced quantum torus, compatible with its defining~relations.

As discussed in the proof of Theorem \ref{thm:pi}, the center of the reduced quantum torus coincides with its coefficient field for arbitrary $\kappa$. Consequently, the generators $s_k$ and $\pi_l$ define automorphisms of the reduced quantum skew field. The existence of the discrete time evolution then follows from the decomposition~\eqref{eq:T} of the translation $T$. 

By Corollary~\ref{thm:norm}, the normalization conditions are preserved under the $T$-action and allow us to express the elements $f_{2m}$ and $f_{2m+1}$ in terms of the remaining elements:
\begin{align}
    &&
    f_{2m}
    &=
    \br{f_0 f_2 \dots f_{2m-2}}^{-1},
    &
    f_{2m+1}
    &=
    \br{f_1 f_3 \dots f_{2m-1}}^{-1}.
    &&
\end{align}
Thus, the resulting system has order $2m$.

Furthermore, the invariance of the cyclic commutation relations under the $T$-action follows from Corollary~\ref{thm:Iij_T}. In particular, since $\kappa=I_{01}$, we have $T(\kappa)=\kappa$.
\end{proof}

\medskip
Below, we present the first two members of the hierarchy. In the case of the first member, which serves as a motivating example for our construction, we also discuss how the centrality condition on the elements $I_{ij}$ arises naturally when investigating the commutativity relation $\pi_1\pi_2=\pi_2\pi_1$.

\subsection{The first member}
\label{sec:qPVI1}
By Theorems \ref{thm:s} and \ref{thm:pi}, the non-trivial action of the extended birational representation of the affine Weyl group $\widetilde W(D_5^{(1)})$ is given by
\begin{gather}
    \label{eq:D5_s}
    \begin{aligned}
    &&
    s_1 (f_0)
    &= a_1 \, f_0 \br{f_1 + v_1^{-1}} \br{f_1 + u_1}^{-1}
    ,
    &
    s_1 (f_2)
    &= a_1^{-1} \br{f_1 + u_1} \br{f_1 + v_1^{-1}}^{-1} f_2 
    ,
    &&
    \\[2mm]
    &&
    s_2 (f_1)
    &= a_2 \, f_1 \br{f_2 + v_2^{-1}} \br{f_2 + u_2}^{-1}
    ,
    &
    s_2 (f_3)
    &= a_2^{-1} \br{f_2 + u_2} \br{f_2 + v_2^{-1}}^{-1} f_3,
    &&
    \end{aligned}
\end{gather}
and its extension is defined by
\begin{align}
    \label{eq:D5_pi1}
    \pi_1(f_{0})
    &= f_{2}^{-1} \, f_0^{-1} \, f_2,
    &
    \pi_1(f_{1})
    &= f_{2}^{-1} \, f_1 \, f_2,
    &
    \pi_1(f_2)
    &= f_2^{-1},
    &
    \pi_1(f_3)
    &= (f_1\,f_2)^{-1} \, (f_2 \, f_1) \, f_3
    ,
    \\[2mm]
    \label{eq:D5_pi2}
    \pi_2(f_{0})
    &= f_0 \, (f_2 \, f_1) \, (f_1 \, f_2)^{-1},
    &
    \pi_2(f_{1})
    &= f_{1}^{-1},
    &
    \pi_2(f_2)
    &= f_1 \, f_2 \, f_1^{-1},
    &
    \pi_2(f_3)
    &= f_1 \, f_3^{-1} \, f_1^{-1}
    ,
    \\[2mm]
    \label{eq:D5_pi3}
    \pi_3(f_{0})
    &= f_3^{-1},
    &
    \pi_3(f_{1})
    &= f_{2}^{-1},
    &
    \pi_3(f_2)
    &= f_1^{-1},
    &
    \pi_3(f_3)
    &= f_0^{-1}
    .
\end{align}
The commutativity relation $\pi_1\pi_2=\pi_2\pi_1$ imposes the following conditions on the elements $f_j$:
\begin{align}
    f_1 f_2 f_1^{-1}
    &= f_2^{-1} f_1 f_2 f_1^{-1} f_2,
    &
    f_1 f_2^{-1} f_1^{-1} f_2 f_1^{-1}
    &= f_2^{-1} f_1^{-1} f_2,
    \\
    f_1 f_2^{-1} f_1^{-1}
    &= f_2^{-1} f_1 f_2^{-1} f_1^{-1} f_2,
    &
    f_1 f_2^{-1} f_1 f_2 f_1^{-1}
    &= f_2^{-1} f_1 f_2
    ,
\end{align}
which can be rewritten with the help of multiplicative commutators $I_{ij} = f_i \, f_j \, f_i^{-1} \, f_j^{-1}$ as
\begin{align}
    \label{eq:D5_fq_cond}
    f_1 \, I_{12}
    &= I_{12} \, f_1,
    &
    f_2 \, I_{12}
    &= I_{12} \, f_2,
    &
    f_1 \, I_{21}
    &= I_{21} \, f_1,
    &
    f_2 \, I_{21}
    &= I_{21} \, f_2.
\end{align}
Thus, $\pi_1$, $\pi_2$ commute if the elements $I_{12}$, $I_{21}$ commute with both $f_1$ and $f_2$ (cf.~Theorem~\ref{thm:pi}).

\medskip
We first derive the discrete system without imposing the normalization conditions of Corollary \ref{thm:norm}. Consider the translation element
\begin{align}
    T
    &= \pi_1 \pi_2 s_1 s_0 s_5 s_1 s_2 s_3 s_4 s_2
    \in 
    \widetilde W(D_5^{(1)}),
\end{align}
corresponding to $m=1$ in \eqref{eq:T}. Its action on the root variables is given by \eqref{eq:T_a}, while the induced evolution of the elements $f_j$ takes the form
\begin{align}
    \bar f_0
    &= (a_0 a_1^2 a_5)^{-1} \, I_1^{-1} \, 
    \left(f_1 + u_1 \right) \,
    \br{f_1 + v_1^{-1}}^{-1} \, 
    \left(f_1 + a_0^{2} u_1\right) \, 
    \br{f_1 + a_5^{-2} v_1^{-1}}^{-1} \, I_{12} \, f_2
    ,
    \\[2mm]
    \underline{f}_1
    &= \br{a_2^2 a_3 a_4}^{-1}
    I_{21} \,
    \left(f_2 + a_3^{2} \, u_2\right) \,
    \br{f_2 + a_4^{-2} v_2^{-1}}^{-1}\,
    \left(f_2 + u_2\right) \,
    \br{f_2 + v_2^{-1}}^{-1} f_1^{-1}
    ,
    \\[2mm]
    \bar f_2
    &= \br{a_0 a_1^2 a_5}^{-1} \, 
    \br{f_1 + a_0^{2} u_1}^{-1} \,
    \left(f_1 + a_5^{-2} v_1^{-1}\right) \,
    \br{f_1 + u_1}^{-1} \, 
    \left(f_1 + v_1^{-1} \right) \, I_{21} \, f_2^{-1}
    ,
    \\[2mm]
    \underline{f}_3
    &= a_2^2 \, f_1 \,
    \left(f_2 + v_2^{-1}\right) \, 
    \br{f_2 + u_2}^{-1} \, 
    \left(f_2 + a_4^{-2} v_2^{-1}\right) \, 
    \br{f_2 + a_3^2 \, u_2}^{-1} \, 
    I_{12} \, I_2^{-1}
    .
\end{align}

An important property of this system is the preservation of the multiplicative commutator $I_{12}$.
\begin{prop}
Under the conditions \eqref{eq:D5_fq_cond}, the element $I_{12} = f_1 \, f_2 \, f_1^{-1} \, f_2^{-1}$ is $T$-invariant.
\end{prop}
\begin{proof}
Indeed, note that {$I_{21} \, P(f_j) = P(f_j) \, I_{21}$} due to $I_{21} \, f_j = f_j \, I_{21}$, $j = 1,2$. Consequently,
\begin{align}
    &&
    \br{f_1 \, \bar f_1} \, \bar f_2 \, \br{f_1 \, \bar f_1}^{-1}
    &= \bar f_2,
    &
    \br{\bar f_2 \, f_2}^{-1} \, f_1 \, \br{\bar f_2 \, f_2}
    &= \bar f_1
    .
    &&
\end{align}
It yields
\begin{align}
    \bar f_1 \, \bar f_2 \, \bar f_1^{-1}
    &= \br{f_1^{-1} \bar f_2} \, f_1
    = \bar f_2 \, f_2 \, f_1^{-1} \, f_2^{-1} \, f_1
    &\Leftrightarrow&
    &
    \bar f_2^{-1} \, \bar I_{12} \, \bar f_2
    &= f_1^{-1} \, I_{12} \, f_1
    &\Leftrightarrow&
    &
    \bar I_{12}
    &= I_{12},
\end{align}
where the last equivalence follows from
\eqref{eq:D5_fq_cond}.
\end{proof}

\medskip
We now impose the normalization conditions
of Corollary \ref{thm:norm}, namely
\begin{align}
    &&
    f_2
    &= f_0^{-1},
    &
    f_3
    &= f_1^{-1}.
    &&
\end{align}
These conditions reduce the system from four dynamical variables to two. The resulting system reads
\begin{gather}
    \label{eq:qPVI_nc}
    \begin{aligned}
    \bar f_0
    &= (a_0 a_1^2 a_5)^{-1} \, 
    \left(f_1 + u_1 \right) \,
    \br{f_1 + v_1^{-1}}^{-1} \, 
    \left(f_1 + a_0^{2} u_1\right) \, 
    \br{f_1 + a_5^{-2} v_1^{-1}}^{-1} \, I_{01} \, f_0^{-1}
    ,
    \\
    \underline{f}_1
    &= \br{a_2^2 a_3 a_4}\,
    I_{10} \,
    \left(f_0 + a_3^{-2} \, u_2^{-1}\right) \,
    \br{f_0 + a_4^{2} v_2}^{-1}\,
    \left(f_0 + u_2^{-1}\right) \,
    \br{f_0 + v_2}^{-1} f_1^{-1}
    .
    \end{aligned}
\end{gather}
The reduced system admits the multiplicative commutator $I_{01}$ as a conserved quantity. Moreover, $I_{01}$ is central. The system \eqref{eq:qPVI_nc} is equivalent to the non-commutative analog of the sixth $q$-Painlevé equation derived in \cite{bobrova2025non}.  In the commutative limit, it reduces to the classical $q$-Painlevé VI equation~\cite{jimbo1996q}.

\subsection{The second member}
\label{sec:qPVI2}
Let $m = 2$.  By Theorems~\ref{thm:s} and~\ref{thm:pi}, the extended birational representation of the affine Weyl group $W(D_7^{(1)})$ is given by
\begin{gather}
    \label{eq:D7_s}
    \begin{aligned}
    s_1(f_0)
    &=
    a_1 \, f_0
    \br{f_1+v_1^{-1}}
    \br{f_1+u_1}^{-1},
    &
    s_1(f_2)
    &=
    a_1^{-1}
    \br{f_1+u_1}
    \br{f_1+v_1^{-1}}^{-1} f_2,
    \\[2mm]
    s_2(f_1)
    &=
    f_1
    \br{a_2 f_2+1}
    \br{f_2+a_2}^{-1},
    &
    s_2(f_3)
    &=
    \br{f_2+a_2}
    \br{a_2 f_2+1}^{-1} f_3,
    \\[2mm]
    s_3(f_2)
    &=
    f_2
    \br{a_3 f_3+1}
    \br{f_3+a_3}^{-1},
    &
    s_3(f_4)
    &=
    \br{f_3+a_3}
    \br{a_3 f_3+1}^{-1} f_4,
    \\[2mm]
    s_4(f_3)
    &=
    a_4 \, f_3
    \br{f_4+v_4^{-1}}
    \br{f_4+u_4}^{-1},
    &
    s_4(f_5)
    &=
    a_4^{-1}
    \br{f_4+u_4}
    \br{f_4+v_4^{-1}}^{-1} f_5,
    \end{aligned}
\end{gather}
where
\begin{align}
    &&
    u_1
    &=a_1 a_0^{-\frac12}a_7^{\frac12},
    &
    v_1
    &=a_1 a_0^{\frac12}a_7^{-\frac12},
    &
    u_4
    &=a_4 a_5^{-\frac12}a_6^{\frac12},
    &
    v_4
    &=a_4 a_5^{\frac12}a_6^{-\frac12}.
    &&
\end{align}
The remaining actions of the simple reflections on the elements $f_j$ are trivial.
Its extension reads as
\begin{gather}
    \label{eq:D7_pi11}
    \begin{aligned}
    \pi_1(f_0)
    &=
    \br{f_2 f_4}^{-1}
    f_0^{-1}
    \br{f_2 f_4},
    &&&
    \pi_1(f_2)
    &=
    f_4^{-1} f_2^{-1} f_4,
    &&&
    \pi_1(f_4)
    &=
    f_4^{-1},
    \end{aligned}
    \\[2mm]
    \label{eq:D7_pi12}
    \begin{aligned}
    \pi_1(f_1)
    &=
    \br{f_2 f_4}^{-1}
    f_1
    \br{f_2 f_4},
    &&&
    \pi_1(f_3)
    &=
    f_4^{-1} f_3 f_4,
    &&&
    \pi_1(f_5)
    &= \br{f_1 f_2 f_3 f_4}^{-1}
    \br{f_2 f_4 f_1 f_3} f_5
    \end{aligned}
    \\[2mm]
    \label{eq:D7_pi3}
    \begin{aligned}
    \pi_3(f_j)
    &= f_{5-j}^{-1},
    &&&
    (j&=0,\dots,5),
    &&&
    \pi_2
    &= \pi_3 \pi_1 \pi_3
    .
    \end{aligned}
\end{gather}

\medskip
In contrast to the first member of the hierarchy, we derive the discrete system directly under the assumptions of Theorem~\ref{thm:qPVI_hierarchy}. Namely, we impose the normalization conditions
\begin{align}
    \label{eq:D7_norm}
    &&
    I_1
    &= f_0 f_2 f_4=1,
    &
    I_2
    &= f_1 f_3 f_5=1,
    &&
\end{align}
and the cyclic commutation relations
\begin{align}
    \label{eq:D7_comm}
    &&
    f_j f_{j+1}
    &=
    \kappa \, f_{j+1}f_j,
    &
    f_i f_j
    &=
    f_j f_i
    \quad
    (j\not\equiv i \pm1 \,\, (\text{\rm mod } 6)),
    &&
\end{align}
where $\kappa := I_{01} \in \mathcal{Z}(\mathcal{R})$ and the indices are taken modulo $6$.

Due to the relations \eqref{eq:D7_comm}, the formulas \eqref{eq:D7_pi11}, \eqref{eq:D7_pi12}, and \eqref{eq:D7_pi3} can be simplified as follows:
\begin{align}
    \label{eq:D7_pi1_red}
    \pi_1(f_0)
    &=f_0^{-1},
    &
    \pi_1(f_1)
    &=\kappa f_1,
    &
    \pi_1(f_2)
    &=f_2^{-1},
    &
    \pi_1(f_3)
    &=\kappa f_3,
    &
    \pi_1(f_4)
    &=f_4^{-1},
    &
    \pi_1(f_5)
    &=\kappa^{-2}f_5,
    \\[2mm]
    \label{eq:D7_pi2_red}
    \pi_2(f_0)
    &=\kappa^{-2}f_0,
    &
    \pi_2(f_1)
    &=f_1^{-1},
    &
    \pi_2(f_2)
    &=\kappa f_2,
    &
    \pi_2(f_3)
    &=f_3^{-1},
    &
    \pi_2(f_4)
    &=\kappa f_4,
    &
    \pi_2(f_5)
    &=f_5^{-1}.
\end{align}
Taking into account that $\pi_1(\kappa) = \pi_2(\kappa)=\kappa^{-1}$, we obtain
\begin{align}
    \label{eq:D7_pi1pi2}
    \pi_1\pi_2(f_j)
    &= \pi_2\pi_1(f_j)
    = \pbr{
    \kappa^2 f_j^{-1}, \,\, j = 0, 5; \,\,
    \kappa^{-1}f_j^{-1}, \,\, j = 1, 2, 3, 4
    }
\end{align}
In particular, the commutativity relation $\pi_1\pi_2=\pi_2\pi_1$ does not impose any additional restrictions on $\kappa$.

\medskip
Consider the translation element
\begin{align}
    T
    &= \pi_1\pi_2
    s_2 s_1 s_0 s_7
    s_1 s_2 s_3 s_4
    s_5 s_6 s_4 s_3
    \in\widetilde W(D_7^{(1)}),
\end{align}
corresponding to $m=2$ in \eqref{eq:T}. Its action on the root variables is given by
\begin{align}
    \label{eq:D7_T_a}
    &&
    T(a_2, a_3)
    &= \br{q a_2,q^{-1}a_3},
    &
    q
    &= a_0 a_7
    \br{a_1 a_2 a_3 a_4}^{2}
    a_5 a_6,
    &&
\end{align}
while the remaining root variables are invariant.

To present the induced evolution of the elements $f_j$ we substitute the formulas \eqref{eq:D7_s}--\eqref{eq:D7_pi3} into the expression for the translation $T$. We obtain the non-commutative ``rational'' expressions, some of whose factors depend on the same element and have central coefficients. Thus, the factors in each of these expressions commute with each other. The induced evolution of the elements $f_j$ then takes the form
\begin{align}
    \bar f_0
    &= \kappa^2 f_0^{-1} \,
    \br{a_2 u_1 g_1+\kappa} \,
    \br{g_1+\kappa a_2 v_1}^{-1} \,
    \br{a_0^2 a_2 u_1 g_1+\kappa} \,
    \br{g_1+\kappa a_7^2 a_2 v_1}^{-1},
    \\[2mm]
    \underline f_1
    &= \kappa^{-1} \,
    \br{\underline a_2+\kappa\underline f_2} \,
    \br{1+\kappa\underline a_2\underline f_2}^{-1} \,
    \br{
        \kappa\br{a_0 u_1}^2\underline a_2
        f_0^{-1}\underline f_0^{-1}
        \underline f_2^{-1}+1
    } \,
    \br{
        \kappa f_0^{-1}\underline f_0^{-1}
        \underline f_2^{-1}
        +\br{a_0 u_1}^2\underline a_2
    }^{-1}
    f_1^{-1},
    \\[2mm]
    \bar f_2
    &= \kappa \bar f_0^{-1} f_0^{-1} f_2^{-1} \,
    \br{
        q+a_3\br{\kappa a_5 u_4}^2
        f_3 f_1 \bar f_1
    } \,
    \br{
        a_3 \br{a_5 u_4}^2
        +q\kappa^2 f_3 f_1 \bar f_1
    }^{-1} \,
    \br{\bar f_3+\bar a_3} \,
    \br{1+\bar a_3\bar f_3}^{-1},
    \\[2mm]
    \underline f_3
    &= \kappa^{-2} \,
    \br{g_3+a_3a_5^2 u_4} \,
    \br{a_3 a_6^2 v_4 g_3+1}^{-1} \,
    \br{g_3+a_3u_4} \,
    \br{a_3 v_4 g_3+1}^{-1}
    f_3^{-1} f_1^{-1}\underline f_1^{-1},
    \\[2mm]
    \bar f_4
    &= \kappa^{-1} \,
    \br{1+\bar a_3\bar f_3} \,
    \br{\bar f_3+\bar a_3}^{-1} \,
    \br{
        a_3 \br{a_5 u_4}^2
        +q\kappa^2 f_3 f_1 \bar f_1
    } \,
    \br{
        q+a_3 \br{\kappa a_5 u_4}^2
        f_3 f_1 \bar f_1
    }^{-1}
    f_4^{-1},
    \\[2mm]
    \underline f_5
    &= \kappa^2 f_5^{-1} \,
    \br{a_3 a_6^2 v_4 g_3+1} \,
    \br{g_3+a_3 a_5^2 u_4}^{-1} \,
    \br{a_3 v_4 g_3+1} \,
    \br{g_3+a_3 u_4}^{-1},
\end{align}
where
\begin{align}
    &&
    g_1
    &:= f_1^{-1} \br{a_2+\kappa f_2} \br{1+\kappa a_2 f_2}^{-1},
    &
    g_3
    &:= \br{f_3+a_3} \br{a_3 f_3+1}^{-1} f_4.
    &&
\end{align}

\medskip
The normalization conditions \eqref{eq:D7_norm} allow us to express the elements $f_4$ and $f_5$ in terms of the remaining dynamical variables. Hence, the above system reduces from six dynamical variables to four, and we arrive at\begin{align}
    \label{eq:qPVI2_nc}
    &\begin{aligned}
    \bar f_0
    = \kappa^2 f_0^{-1}
    \br{a_2 u_1 g_1 + \kappa} \,
    \br{g_1 + \kappa a_2 v_1}^{-1} \,
    \br{a_0^2 a_2 u_1 g_1 + \kappa} \,
    \br{g_1 + \kappa a_7^2 a_2 v_1}^{-1},
    \end{aligned}
    \\[2mm]
    &\begin{aligned}
    \underline f_1
    = \kappa^{-1} \,
    &\br{\underline a_2 + \kappa \underline f_2} \,
    \br{1+\kappa\underline a_2\underline f_2}^{-1}
    \br{
        \kappa \br{a_0 u_1}^2 \underline a_2
        f_0^{-1}\underline f_0^{-1}
        \underline f_2^{-1}+1
    } \,
    \br{
        \kappa f_0^{-1}\underline f_0^{-1}
        \underline f_2^{-1}
        + \br{a_0 u_1}^2 \underline a_2
    }^{-1}
    f_1^{-1},
    \end{aligned}
    \\[2mm]
    &\begin{aligned}
    \bar f_2
    = \kappa \bar f_0^{-1} f_0^{-1} f_2^{-1}
    \br{
    q+a_3(\kappa a_5u_4)^2
    f_3f_1\bar{f}_1
    } \,
    \br{
    a_3(a_5u_4)^2+
    q\kappa^2 f_3f_1\bar{f}_1
    }^{-1}
    \br{\bar{f}_3+\bar{a}_3} \,
    \br{1+\bar{a}_3\bar{f}_3}^{-1},
    \end{aligned}
    \\[2mm]
    &\begin{aligned}
    \underline f_3
    = \kappa^{-2} \,
    \br{g_3 + a_3 a_5^2 u_4} \,
    \br{a_3 a_6^2 v_4 g_3+1}^{-1} \,
    \br{g_3 + a_3 u_4} \,
    \br{a_3 v_4 g_3+1}^{-1}
    f_3^{-1} f_1^{-1} \underline f_1^{-1}.
    \end{aligned}
\end{align}
Here $g_3 = \br{f_3+a_3} \br{a_3 f_3+1}^{-1} f_2^{-1}f_0^{-1}$.

\section{Quantum tori and Poisson structures}
\label{sec:quantum_Poisson}

The cyclic commutation relations \eqref{eq:fij_cyclic} admit a natural interpretation in terms of a quantization of a log-canonical Poisson bracket (see, e.g. \cite{fock2009cluster}, \cite{reshetikhin1996semiquantum}).
Such quantizations also appear in the context of the birational representations of affine Weyl groups associated with the Painlevé equations \cite{hasegawa2011quantizing},~\cite{kuroki2011quantum},~\cite{hasegawa2013quantizing}.

Namely, setting $\kappa=\exp(\hbar)$, we rewrite the commutation relations \eqref{eq:fij_cyclic} as
\begin{align}
    \label{eq:quantum_torus}
    f_i f_j
    &= \exp\br{\hbar b_{ij}} \, f_j f_i,
\end{align}
where the entries of the skew-symmetric matrix $B=(b_{ij})_{i,j=0}^{N}$ are given by
\begin{align}
    \label{eq:Poisson_B}
    b_{ij}
    &=
    \pbr{
    1, \, \, j \equiv i + 1 \,\,  
    \br{\text{\rm mod }{N+1}}; \,\,
    {-1}, \, \, j \equiv i - 1 \,\,  
    \br{\text{\rm mod }{N+1}}; \,\,
    0, \text{\rm otherwise}
    }
    .
\end{align}
In the semiclassical limit $\hbar\to 0$, the relations \eqref{eq:quantum_torus} give rise to the log-canonical Poisson bracket
\begin{align}
    \label{eq:Poisson_fij}
    \pbr{f_i,f_j}
    &:= \lim_{\hbar\to 0}
    \frac{f_i f_j-f_j f_i}{\hbar}
    = b_{ij} \, f_i f_j,
\end{align}
where, on the right-hand side, the elements $f_i$ and $f_j$ are understood as their commutative counterparts. Here and below, the parameters $a_i$ are assumed to be Casimir functions. The Jacobi identity follows directly from the log-canonical form of the bracket.

\medskip

Let us now discuss the geometric meaning of the normalization conditions $I_1=I_2=1$ imposed in Section~\ref{sec:qPVIm}. To this end, we investigate the degeneracy of the Poisson bracket \eqref{eq:Poisson_fij} in the commutative setting.

\begin{prop}
\label{thm:Poisson_Casimir}
The elements $I_1$ and $I_2$ are functionally independent Casimir functions of the Poisson bracket~\eqref{eq:Poisson_fij}. For fixed values of the parameters $a_i$, their common level sets are $2m$-dimensional symplectic leaves of the corresponding Poisson torus.
\end{prop}
\begin{proof}
The matrix $B$ has rank $2m$ and its kernel is given by
\begin{align}
    \ker B
    &=
    \operatorname{span}
    \abr{
        \br{1,0,1,0,\dots,1,0}^{\rm T},
        \br{0,1,0,1,\dots,0,1}^{\rm T}
    }.
\end{align}
The corresponding Casimir functions are precisely the elements $I_1$ and $I_2$ introduced in Proposition~\ref{thm:int}:
\begin{align}
    &&
    I_1
    &= f_0 f_2 \dots f_{2m},
    &
    I_2
    &= f_1 f_3 \dots f_{2m+1}.
    &&
\end{align}
Indeed, by using the Leibniz rule and \eqref{eq:Poisson_fij}, we obtain
\begin{align}
    &&
    \{I_1,f_j\}
    &=0,
    &
    \{I_2,f_j\}
    &=0
    &
    (j=0,\dots,2m+1).
    &&
\end{align}
Thus, for fixed values of the parameters $a_i$, the normalization conditions $I_1=I_2=1$ determine a $2m$-dimensional symplectic leaf of the corresponding Poisson torus.
\end{proof}

Note that, even without imposing the normalization conditions $I_1=I_2=1$, the elements $I_1$ and $I_2$ are central in the quantum torus defined by the cyclic commutation relations \eqref{eq:fij_cyclic}. Hence, the normalization conditions can be interpreted as a central reduction of the quantum torus and, in the semiclassical limit, as a restriction to a symplectic leaf of the corresponding Poisson torus. Moreover, the Poisson bracket on the reduced torus is encoded by the principal submatrix $B_{\rm red} = (b_{ij})_{i,j=0}^{2m-1}$ of the matrix $B$ defined in \eqref{eq:Poisson_B}. Its non-degeneracy follows from the fact that the normalization conditions determine a symplectic leaf.

\medskip
We next consider the compatibility of the Poisson bracket \eqref{eq:Poisson_fij} with the action of the extended affine Weyl group.
Since the cyclic commutation relations \eqref{eq:fij_cyclic} are preserved under the $\widetilde W$-action, the corresponding properties of the Poisson bracket can be obtained by passing to the semiclassical limit.

\begin{prop}
\label{thm:Poisson_W}
The generators $s_k$ and $\pi_l$ of the extended affine Weyl group $\widetilde W(D_{2m+3}^{(1)})$ are, respectively, Poisson and anti-Poisson transformations with respect to the bracket \eqref{eq:Poisson_fij}. Namely,
\begin{align}
    \label{eq:Poisson_sp}
    &&
    \pbr{s_k(f_i),s_k(f_j)}
    &= s_k \br{\pbr{f_i,f_j}},
    &
    \pbr{\pi_l(f_i),\pi_l(f_j)}
    &= -\pi_l\br{\pbr{f_i,f_j}},
    &&
\end{align}
where $k = 0, \dots, 2m+3$ and $l = 1,2,3$. In particular, the translation $T$ given in \eqref{eq:T} is a Poisson map.
\end{prop}

\begin{proof}
Recall that the generators $s_k$ preserve the parameter $\kappa$, while the generators $\pi_l$ invert it (see \eqref{eq:Wext_I01}). Applying these transformations to the commutation relations \eqref{eq:quantum_torus}, we obtain
\begin{align}
    &&
    s_k(f_i) \, s_k(f_j)
    &= \exp(\hbar b_{ij}) \,\, s_k(f_j) \, s_k(f_i),
    &
    \pi_l(f_i) \, \pi_l(f_j)
    &= \exp(-\hbar b_{ij}) \,\, \pi_l(f_j) \, \pi_l(f_i).
    &&
\end{align}
Passing to the semiclassical limit $\hbar\to 0$, we arrive at
\begin{align}
    \pbr{s_k(f_i),s_k(f_j)}
    &= b_{ij} \, s_k(f_i) s_k(f_j)
    = s_k\br{\pbr{f_i,f_j}},
    &
    \pbr{\pi_l(f_i),\pi_l(f_j)}
    &= - b_{ij} \, \pi_l(f_i) \pi_l(f_j)
    = - \pi_l\br{\pbr{f_i,f_j}},
\end{align}
where the transformations on the right-hand side are understood in the commutative limit. Thus, the generators $s_k$ and $\pi_l$ are Poisson and anti-Poisson transformations, respectively.

Moreover, the composition $\pi_1 \, \pi_2$ is a Poisson map and, hence, the $T$-operator \eqref{eq:T} is also a~Poisson~map.
\end{proof}

Since the normalization conditions are preserved under the $T$-action and determine a symplectic leaf by Proposition~\ref{thm:Poisson_Casimir}, we immediately obtain the following result.

\begin{corl}
\label{thm:symplectic_T}
The commutative counterparts of the systems given in Theorem~{\rm\ref{thm:qPVI_hierarchy}} are birational symplectic maps with the corresponding parameter evolution \eqref{eq:T_a}.
\end{corl}

\begin{exmp}
For the first member of the hierarchy, associated with the extended affine Weyl group of~type~$D_5^{(1)}$, the reduced Poisson bracket reads as
\begin{align}
    \label{eq:Poisson_qPVI}
    \pbr{f_0, f_1}
    &= f_0 f_1,
\end{align}
while, for the second member, associated with the extended affine Weyl group of type $D_7^{(1)}$, we have
\begin{gather}
    \label{eq:Poisson_qPVI2}
    \begin{aligned}
    \pbr{f_0, f_1}
    &= f_0 f_1,
    &
    \pbr{f_1, f_2}
    &= f_1 f_2,
    &
    \pbr{f_2, f_3}
    &= f_2 f_3,
    &
    \pbr{f_0, f_2}
    &= 0,
    &
    \pbr{f_0, f_3}
    &= 0,
    &
    \pbr{f_1, f_3}
    &= 0.
    \end{aligned}
\end{gather}
Both brackets are non-degenerate on the corresponding reduced tori.
\end{exmp}

\section{Discussion}

The results obtained in the present paper suggest several directions for further investigation.

\medskip
It is natural to explore the degenerations of the constructed birational representations of type $D_{2m+3}^{(1)}$ to those of types $D_{2m+2}^{(1)}$ and $D_{2m+1}^{(1)}$.
Following the limiting procedure proposed in~\cite{masuda2015q} in the commutative setting, one may expect to recover non-commutative analogues of the Sasano systems of additive type~\cite{sasano2006higher}.
In connection with this problem, we note that a non-commutative birational representation of the affine Weyl group of type $D_{2m+1}^{(1)}$ has already been constructed in \cite{bobrova2024affine}. We leave the detailed discussion of the even-rank case, the investigation of the corresponding degenerations, and the connection with the Sasano systems for a separate paper.

\medskip
Another direction concerns constructive approaches to obtaining non-commutative extended birational representations of affine Weyl groups.
In the commutative setting, such representations can be obtained within the tropical framework developed in \cite{tsuda2009tropical} or through reductions of integrable hierarchies, such as the $q$-KP and $q$-UC hierarchies  \cite{kajiwara2002q}, \cite{tsuda2005universal}, \cite{tsuda2006q}, \cite{tsuda2009universal}.
It would be interesting to extend these approaches to the non-commutative setting.
In particular, one may ask whether the ordering of the non-commutative factors and the commutation relations between the dynamical variables can be recovered from the underlying geometric and combinatorial data. Some steps in this direction have already been made~in~\cite{bobrova2026non}.

\medskip
The quantum torus realization of the constructed hierarchy also suggests a possible connection with the theory of cluster algebras and their quantizations~\cite{fock2009cluster}.
Motivated by the construction of birational Weyl
group actions in terms of cluster mutations
developed by T.~Masuda, N.~Okubo, and T.~Tsuda \cite{masuda2023birational}, it would be interesting to investigate whether the skew-symmetric matrix $B$ introduced in Section~\ref{sec:quantum_Poisson} can be associated with suitable cluster data and whether the action of the translation $T$ can be realized as a sequence of quantum cluster mutations and permutations (see also \cite{bershtein2018cluster}).

\medskip
On the other hand, the results on reductions of non-commutative discrete integrable systems motivate the problem of deriving the constructed hierarchy as a reduction of a non-commutative analogue of the $q$-UC hierarchy. Such a derivation would complement the approach based on birational representations of affine Weyl groups and provide a way to obtain the corresponding Lax representations.

\medskip
A further question concerns the construction of particular solutions of the resulting systems. Recall that the relation between the sixth $q$-Painlev\'e equation and the $q$-UC hierarchy allows one to describe a class of its algebraic solutions in terms of universal characters \cite{tsuda2006q}. In view of the existing theory of non-commutative symmetric functions \cite{gelfand1995noncommutative}, it is natural to expect that non-commutative analogues of universal characters can be used to construct particular solutions of the hierarchy presented in this paper.

    
    
    \bibliographystyle{alpha}
    \bibliography{bib}
\end{document}